\documentclass[conference,compsoc]{IEEEtran}

\ifCLASSOPTIONcompsoc
  \usepackage[nocompress]{cite}
\else
  \usepackage{cite}
\fi

\usepackage{graphicx}
\usepackage{accsupp}
\usepackage{amsmath}
\usepackage{array}
\usepackage{url}
\usepackage{enumitem}
\usepackage{threeparttable}
\usepackage{algorithmic,algorithm}
\usepackage{multirow}
\usepackage{booktabs}
\usepackage{pifont} 
\usepackage{amssymb}
\usepackage{makecell}
\usepackage{tikz}
\usepackage{pgfplots}  
\usepackage{xcolor}
\usepackage{tabularx}
\usepackage{tcolorbox}
\usepackage{stfloats}
\usepackage{placeins}
\definecolor{takeawayink}{HTML}{234B70}
\definecolor{takeawayfill}{HTML}{EDF3F8}
\newcounter{takeawaycount}
\newsavebox{\takeawaycontent}
\newcommand{\takeaway}[1]{%
  \par\nobreak\addvspace{4pt}\noindent
  \begingroup
  \stepcounter{takeawaycount}%
  \sbox{\takeawaycontent}{%
    \parbox{\dimexpr\linewidth-14pt\relax}{%
      \normalfont\normalsize\raggedright
      {\color{takeawayink}\bfseries Takeaway.} #1\par
      \typeout{TAKEAWAY-LINES \thetakeawaycount: \the\prevgraf}%
    }}%
  \tcbox[on line,
    colback=takeawayfill,colframe=takeawayink,
    boxrule=0.45pt,leftrule=2.5pt,arc=1pt,outer arc=1pt,
    boxsep=0pt,left=6pt,right=5pt,top=3pt,bottom=3pt]{%
    \usebox{\takeawaycontent}}%
  \endgroup
  \par\addvspace{4pt}%
}

\renewcommand{\paragraph}[1]{\par\smallskip\noindent\textbf{#1.}}

\definecolor{mycolorred}{RGB}{176, 30, 34} 
\definecolor{mycolorgreen}{RGB}{64, 182, 73} 
\definecolor{mycolorblue}{RGB}{64, 182, 73} 
\definecolor{color_loss_actor}{HTML}{40c3c4}
\definecolor{color_loss_critic}{HTML}{d0859e}

\usepackage{hyperref}
\hypersetup{
  colorlinks=true,   
  citecolor=mycolorgreen,  
  linkcolor=mycolorred,
  urlcolor=blue
}

\ifCLASSOPTIONcompsoc
  \usepackage[caption=false,font=footnotesize,labelfont=sf,textfont=sf]{subfig}
\else
  \usepackage[caption=false,font=footnotesize]{subfig}
\fi

\DeclareSubrefFormat{myparens}{#1(#2)}
\makeatletter
\newcommand{\rmnum}[1]{\romannumeral #1}
\newcommand{\Rmnum}[1]{\expandafter\@slowromancap\romannumeral #1@}
\makeatother

\usepgfplotslibrary{groupplots}
\pgfplotsset{compat=1.18}

\definecolor{bfrl}{RGB}{158,39,33}
\definecolor{rf}{RGB}{255,105,180}
\definecolor{holmes}{RGB}{138,43,226}
\definecolor{varcnn}{RGB}{255,165,0}
\definecolor{ares}{RGB}{0,139,139}
\definecolor{df}{RGB}{0,128,0}
\definecolor{tiktok}{RGB}{0,0,139}
\definecolor{awf}{RGB}{255,215,0}

\begin{document}

\title{Unravel: Robust Multi-Tab Website Fingerprinting through Reinforcement Learning-Based Sequential Traffic Disentanglement
}

\author{
  \IEEEauthorblockN{
    Hao Fu\IEEEauthorrefmark{1},
    Degang Sun\IEEEauthorrefmark{2},
    Jinxia Wei\IEEEauthorrefmark{2},
    Wei Wan\IEEEauthorrefmark{2},
    Chun Long\IEEEauthorrefmark{2}, and
    Peng Gao\IEEEauthorrefmark{1}
  }
  \IEEEauthorblockA{\IEEEauthorrefmark{1}Virginia Tech, USA\\
  \{haofu26, penggao\}@vt.edu}
  \IEEEauthorblockA{\IEEEauthorrefmark{2}Computer Network Information Center, Chinese Academy of Sciences, China\\
  \{dgsun, weijinxia, wanwei, anquanip\}@cnic.cn}
}

\maketitle

\begin{abstract}
Website fingerprinting (WF) attacks infer visited websites from encrypted traffic metadata. Although existing attacks achieve high success rates, identifying interleaved website patterns in realistic dynamic network conditions remains challenging. To this end, we propose a novel website-pattern disentanglement strategy that assigns and assembles traffic fragments to reconstruct individual website patterns. However, reconstructing these patterns is challenging because complete reference patterns are unavailable in dynamic environments, and similarities across monitored websites make fragment assignment ambiguous.

In this work, we present Unravel, a robust WF framework that uses online reinforcement learning with environmental supervision to sequentially disentangle website traffic. Specifically, Unravel assigns observed traffic fragments to target website categories based on their similarity to historical local patterns.
To avoid greedy mismatches, Unravel uses the reconstruction of complete traffic patterns in temporal order as a long-term reward, guiding fragment assembly to maintain consistency with current traffic pattern while accounting for subsequent fragment assignments. The reconstructed patterns are used to learn a similarity embedding space for website identification through comparison with target website embeddings. Experimental results show that Unravel improves F1 scores over previous WF attacks by 14.89 points in the open-world setting and by 24.9 points on datasets with noise and WF defenses. 
To further evaluate its performance in realistic dynamic network conditions, we construct a multi-tab browsing traffic dataset in which websites are visited at random and continuously evaluate WF attacks. On this dataset, Unravel achieves an F1 score of 96.7\% with only 40\% of the traffic observed, while exceeding the detection accuracy of existing WF attacks by an average of 27.25 points.

\end{abstract}
\IEEEpeerreviewmaketitle

\section{Introduction}
Website fingerprinting (WF) attacks infer visited websites from encrypted traffic metadata~\cite{sirinam2018deep,rahman2019tik}, including in multi-tab browsing sessions~\cite{deng2023robust,deng2025towards}. However, dynamic network conditions affect the success rate of WF attacks because observed website patterns differ from training samples, including in packet sequences and packet inter-arrival times under perturbations such as network delays, packet loss, and defensive padding~\cite{qian2024enhancing,wang2017walkie,de2020trafficsliver}. Existing multi-tab attacks formulate WF as multi-label classification~\cite{deng2023robust,deng2025towards}, but the learned traffic-to-label mappings become unreliable when observed website patterns differ from training samples. Updating website patterns from incoming traffic adapts the learned mappings to dynamic network conditions. However, each observation contains traffic from different websites, making direct pattern updates prone to incorporating fragments from unrelated websites.

To address the challenge of cross-website interference in pattern updates, our idea is to disentangle individual website patterns for robust WF under dynamic network conditions. Disentanglement assigns incoming fragments to candidate website sequences for assembly in observation order, yet fragment assignment faces two difficulties. (\rmnum{1}) \textit{Complete reference patterns are unavailable under current conditions.} Website patterns collected for training or observed in previous sessions differ from current traffic under dynamic network conditions and cannot directly guide reconstruction. (\rmnum{2}) \textit{Similar local patterns make fragment assignment ambiguous.} Different websites share similar short packet sequences, making fragment attribution ambiguous. Ambiguous fragment attribution leads to incorrect assignments that also affect subsequent fragment matching. For example, loading a news page and a shopping page in separate tabs may produce the same sequence of one outgoing packet followed by two incoming packets in each tab. If a fragment from the news page is appended to the shopping page's sequence, the next news fragment may match that misplaced fragment and be assigned to the shopping page as well.

To reduce fragment misassignments and prevent propagation to subsequent matching decisions, we model website-pattern disentanglement as a sequential decision problem and maximize cumulative rewards over the assembly process. The key insight is that under dynamic network conditions, dispatching observed traffic segments to distinct website patterns progressively assembles complete website sequences directly from the environment. Using local similarity as the reward signal, a cumulative reward maximization algorithm favors assignments that improve alignment with subsequent segments while penalizing misassignments.

\paragraph{Our Work}
In this paper, we present \textsc{Unravel}, a robust multi-tab website fingerprinting (WF) framework that decouples website-pattern reconstruction from website identification to address traffic interleaving and dynamic network perturbations. Rather than classifying mixed packet streams directly, \textsc{Unravel} first reconstructs individual traffic sequences from observed multi-tab traces via online reinforcement learning, and subsequently matches these reconstructed patterns against reference embeddings learned offline for monitored websites.
Specifically, \textsc{Unravel} operates through three components:

\emph{Adaptive Burst Segmentation.} To avoid the high computational overhead and local ambiguity of packet-by-packet attribution, an adaptive burst segmenter groups recurring consecutive bursts into composite traffic fragments using byte-pair encoding over aggregated traffic matrices, validating candidate groups against historical local patterns before forwarding them for assignment.

\emph{Sequential Traffic Disentanglement.} To resolve attribution ambiguity when local traffic patterns are shared across websites and complete reference traces are unavailable, a traffic disentangler sequentially appends incoming fragments to candidate website sequences in observation order. Guided by a pattern evaluator that combines historical local-pattern matching rewards with long-term cumulative return predictions, \textsc{Unravel} updates its assignment policy online to penalize greedy mismatches that degrade subsequent sequence assembly.

\emph{Embedding-Based Website Identification.} Once individual sequences are assembled, an offline-trained similarity encoder projects online pattern baselines into an embedding space and compares them with labeled website references. By separating sequence reconstruction from label matching, \textsc{Unravel} identifies active visits early before page loading completes and accommodates newly monitored websites without retraining the disentanglement policy.

We evaluate \textsc{Unravel} against seven state-of-the-art WF attacks across three distinct experimental settings: (i) three public benchmarks covering both closed-world and open-world scenarios~\cite{sirinam2018deep, deng2025towards, juarez2016toward}; (ii) perturbed traffic traces incorporating realistic packet delays, capture loss, and active WF defenses; and (iii) a 12-month real-world multi-tab browsing dataset collected across 61 cloud nodes with randomized concurrent website visits. Our evaluation highlights three key findings:

\begin{enumerate}[label=(\arabic*),leftmargin=1.8em,labelsep=0pt,labelwidth=1.8em,align=left,topsep=\smallskipamount,itemsep=\smallskipamount,parsep=0pt]
    \item \textbf{Accurate Identification in Multi-Tab and Open-World Settings.} Across all three closed-world benchmarks, \textsc{Unravel} achieves F1-scores exceeding $99.03\%$, reaching $99.73\%$ on \texttt{Multitab-WF}. In the more challenging open-world setting with unmonitored background traffic, \textsc{Unravel} maintains F1-scores between $92.39\%$ and $93.80\%$, outperforming the strongest baseline, Holmes, by up to $15.00$ points.
    \item \textbf{Strong Resilience to Network Perturbations and WF Defenses.} \textsc{Unravel} effectively preserves discriminative website structure under packet delays, incomplete captures, and active WF defenses. Notably, on traces with simulated packet loss, it achieves an F1-score of $98.35\%$ compared to $78.38\%$ for Holmes, while outperforming Holmes by $13.19$ and $10.40$ points under injected delays and tested WF defenses, respectively.
    \item \textbf{Accurate Early-Stage Identification with Low Overhead.} In continuous multi-tab browsing replay, \textsc{Unravel} reaches an F1-score of $96.67\%$ with only $40\%$ of the traffic observed, exceeding Holmes by $27.25$ points. Furthermore, by grouping recurring bursts prior to attribution, \textsc{Unravel} reduces inference time by $6\times$ and training time by over $120\times$ compared to competing baselines.
\end{enumerate}

These results demonstrate that existing methods formulating multi-tab WF as a static multi-label classification problem degrade rapidly when overlapping page loads combine with network perturbations and traffic defenses. Instead of treating fingerprint identification as a static traffic-to-label mapping problem, \textsc{Unravel} establishes a new paradigm that decouples sequential website-pattern reconstruction from fingerprint matching, enabling robust, early-stage, and label-free adaptive website fingerprinting.

\section{Background and Related Work}
WF attacks exploit website-specific patterns in encrypted packet metadata, whereas WF defenses perturb traffic to reduce website information leakage~\cite{aminuddin2023rise}. We review WF attacks and defenses, with a focus on multi-tab browsing and dynamic network conditions.

\subsection{Traffic Representations and Multi-Tab WF}
\paragraph{Traffic representations}
WF attacks identify websites through representations of encrypted traffic. Feature-based approaches combine statistical or cumulative traffic features with random-forest fingerprinting or SVM classifiers~\cite{hayes2016k,panchenko2016internet,pennekamp2022cumul,xue2009svm}. Deep learning reduces reliance on manual feature engineering~\cite{li2021survey}, enabling convolutional classifiers to extract website fingerprints from packet-direction sequences and directional timing~\cite{sirinam2018deep,rahman2019tik,bhat2018var}. Aggregating packet counts over time intervals further reduces sensitivity to individual packet perturbations~\cite{shen2023subverting}. Packet-sequence representations retain individual packet observations, while aggregated features summarize traffic activity over time intervals. Multi-tab browsing complicates fingerprint extraction by interleaving packets from different websites within a shared traffic trace.

\paragraph{Multi-tab website identification}
To identify websites within interleaved traffic, multi-tab attacks exploit local patterns that remain observable despite overlapping page loads. Multi-label classifiers aggregate correlations among local patterns to identify monitored websites without prior knowledge of the active tab count~\cite{deng2023robust,deng2025towards}. However, changes in packet sequences and timing under dynamic network conditions can cause observed fingerprints to differ from training samples, reducing the reliability of learned traffic-to-label mappings~\cite{qian2024enhancing}. Training models on incoming traffic to adapt to these changes is challenging in multi-tab sessions, where interleaved traffic can cause models to associate fragments from unrelated websites with the target website.

\subsection{Robustness and Online Adaptation}
\paragraph{Traffic perturbations and defenses}
Beyond interleaving, network variability and incomplete capture change the packet sequences and timing available for fingerprinting~\cite{juarez2014critical,qian2024enhancing}. WF defenses deliberately modify the same observations. Padding inserts dummy packets into transmission gaps or the initial portion of a trace~\cite{juarez2016toward,gong2020zero}. Rate regulation reshapes transmission timing, and traffic-cluster anonymization reduces differences among website fingerprints~\cite{holland2020regulator,shen2024real}. Multipath splitting instead restricts the traffic observable on a single path~\cite{de2020trafficsliver,henri2020protecting}. The protection a defense provides depends on how much it disrupts the traffic features used by an attack, while its overhead reflects the additional bandwidth, delay, or other resources it requires~\cite{mathews2023sok}.

\paragraph{Partial-traffic identification}
Recognition from incomplete observations reduces the traffic required for a WF decision. Adaptive traffic-prefix augmentation and supervised contrastive learning associate early-stage traffic with complete reference traces in an embedding space~\cite{deng2024robust}. Learning correlations between partial and complete fingerprints supports identification before page loading completes. However, early-stage traffic preserves a contiguous prefix, whereas capture loss can remove discriminative packets throughout a trace. The observation mechanism determines which fingerprint components remain available. Performance on truncated prefixes does not directly characterize robustness to other forms of incomplete capture.

\paragraph{Online adaptation to changing traffic}
Partial-traffic identification addresses limited observations within a visit. Online adaptation addresses changes in website fingerprints across visits. Online WF can continuously update website representations using labeled traffic collected at Tor exit relays~\cite{cherubin2022online}. Exit-based adaptation provides fresh training observations but requires access to website annotations during deployment. Unravel addresses pattern updates from unlabeled, interleaved observations by coupling sequential burst assignment with historical local-pattern rewards and cumulative reward prediction.

\section{Threat Model}
\begin{figure}[h]
    \centerline{\includegraphics[width=0.5\textwidth]{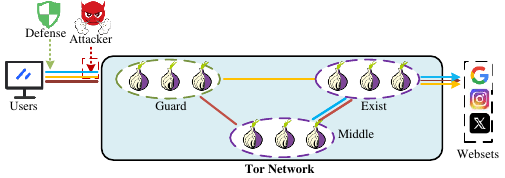}}
    \caption{The threat model of Unravel assumes that users access multi-label websites through the Tor network, and attackers monitor a portion of the users' flawed traffic.}
    \label{fig:threatmodel}
\end{figure}

We consider a local, passive adversary who infers visited websites from packet metadata on a client's encrypted connection (Figure~\ref{fig:threatmodel}). The adversary observes traffic from the client's local network, an ISP, or an on-path intermediate node without decrypting payloads or modifying the connection. Traffic from multiple browser tabs is interleaved, and the number of active websites is unknown.

\paragraph{Observation conditions} We consider three practical conditions. (\rmnum{1}) \textit{Network variability.} Congestion and routing changes introduce delays and timing fluctuations. (\rmnum{2}) \textit{Incomplete observations.} Limited capture windows or visibility into only one of multiple traffic paths restrict the observed traffic. (\rmnum{3}) \textit{WF defenses.} Clients or intermediate nodes may add dummy traffic or regulate transmission rates.

\paragraph{Attacker knowledge and adaptation} The attacker knows the monitored website set and collects labeled reference traffic by visiting these websites, following prior WF settings~\cite{shen2023subverting,deng2024robust}. The websites visited in the observed session and their packet-level attribution are unknown. As network conditions and browsing behavior change, the attacker aims to adapt to incoming traffic without obtaining labels for each observed session or repeatedly retraining offline. The monitored set may also expand as new targets are added, motivating support for additional website labels using newly collected reference traffic.

\paragraph{Closed and open worlds} In the closed world, all visited websites belong to the monitored set, and the attacker identifies which monitored websites appear in a session. In the open world, a session may contain both monitored and unmonitored websites, and the attacker identifies monitored websites even when their traffic is interleaved with unmonitored traffic.

\section{Design of Unravel}
\subsection{Overview of Unravel}
Multi-tab traffic mixes website patterns, while network changes reduce the reliability of fingerprints learned from historical sessions. For robust multi-tab website fingerprinting, Unravel reconstructs individual website patterns through online burst assignment and identifies monitored websites in a similarity embedding space learned offline (Figure~\ref{fig:system}). The framework combines adaptive burst segmentation, sequential traffic disentanglement, and embedding-based identification, separating traffic reconstruction from website labeling.
During segmentation, the \emph{adaptive burst segmenter} proposes recurring burst groups with Burst-BPE over aggregated matrix features and validates the groups against historical local patterns (Section~\ref{sec:bfrl2}). The \emph{traffic disentangler} assigns accepted groups to candidate sequences, while the \emph{pattern evaluator} combines historical matching rewards with cumulative reward predictions to guide online policy updates (Section~\ref{sec:bfrl3}). For identification, reconstructed patterns are grouped into representative baselines and compared with labeled references in the learned embedding space (Section~\ref{sec:bfrl4}).
\input{figures/1_overview}

\subsection{Adaptive Burst Segmentation}
\label{sec:bfrl2}
\paragraph{Aggregated Matrix Representation} Packet-level assignment repeats the website-attribution decision for every packet, while fixed windows group traffic across website boundaries. ABS groups recurring burst patterns before reconstruction using aggregated matrix features, Burst-BPE proposals, and historical pattern validation. Recurring groups receive a single assignment, and groups lacking historical support remain separate.
Exact packet order and burst lengths vary across sessions. We extract directional packet counts, burst counts, and average burst sizes over time slots to compare local traffic activity without exact packet alignment. RF and Holmes demonstrate the robustness of aggregated representations under their evaluated network conditions and WF defenses~\cite{shen2023subverting,deng2024robust}.
For a burst group $b$, timestamps are relative to the first packet and slots have width $\Delta$. The feature matrix $\mathbf{M}_b\in\mathbb{R}^{6\times T_b}$ contains $T_b$ slot vectors
\begin{equation}
\label{equ:burstfea}
\mathbf{m}_{b,j}
=\bigl[n_j^{\uparrow},n_j^{\downarrow},
        c_j^{\uparrow},c_j^{\downarrow},
        \bar{s}_j^{\uparrow},\bar{s}_j^{\downarrow}\bigr]^{\mathsf T}.
\end{equation}
For direction $d$, $n_j^d$ counts packets, $c_j^d$ counts same-direction runs within slot $j$, and $\bar{s}_j^d$ is the average run length in packets, with zero entries for directions absent from the slot. Initial bursts are maximal consecutive same-direction packet runs, while merged traffic groups retain the directional features of their constituent bursts.

\paragraph{Burst-BPE} Continuous matrix features rarely repeat exactly, preventing direct frequency counting. Burst-BPE converts each initial burst $b_i$ into a discrete symbol and learns recurring adjacent combinations using the merging principle of byte-pair encoding~\cite{sennrich2016neural}. The initial symbol is
\begin{equation}
\label{eq:burst_symbol}
u_i=\operatorname{Quant}\!\left(
       \operatorname{Pool}\!\left(\log(\mathbf{1}+\mathbf{M}_{b_i})\right)
     \right).
\end{equation}
The logarithm is applied elementwise, pooling produces a fixed-size descriptor, and quantization uses feature bins fitted on training traffic. Log scaling limits the numerical dominance of large counts. Each symbol retains its continuous matrix and ordered packet membership for subsequent disentanglement.
To identify reusable combinations without website labels, Burst-BPE counts adjacent pairs within historical sessions and selects the most frequent eligible pair at merge iteration $r$
\begin{equation}
\label{eq:burst_bpe}
(u_r^\star,v_r^\star)
=\operatorname*{arg\,max}_{(u,v)\in\mathcal{A}_r}
 C_r(u,v).
\end{equation}
$C_r$ counts pairs in the current tokenization, and $\mathcal{A}_r$ contains pairs satisfying the minimum frequency and maximum group-length constraints. Historical traffic segments matching $(u_r^\star,v_r^\star)$ are encoded as composite burst symbols before pair frequencies are updated, with each burst included in at most one replacement per iteration. Merging ends at the vocabulary limit or when $\mathcal{A}_r$ is empty. During detection, the historical burst-pair merge rules identify recurring traffic groups within a bounded buffer of completed bursts. Bursts outside the merge vocabulary retain individual assignments, preserving unfamiliar website traffic for reconstruction.
A burst symbol $u$ represents $\ell(u)$ original bursts. Composite website-traffic segments preserve the order of their constituent bursts, with $\ell(uv)=\ell(u)+\ell(v)$. With minimum pair frequency $f_{\min}$ and maximum group length $L_{\max}$, eligible pairs satisfy
\begin{equation}
\label{eq:bpe_eligibility}
\mathcal{A}_r=\bigl\{(u,v)\bigm|
 C_r(u,v)\geq f_{\min},\;
 \ell(uv)\leq L_{\max}\bigr\}.
\end{equation}
The frequency constraint excludes rare combinations from the merge vocabulary. The length constraint bounds how many bursts share a destination decision, limiting the amount of traffic affected by an incorrect group assignment. Composite burst symbols preserve sequences of distinct local traffic patterns. Merge selection follows repeated adjacency of matrix descriptors rather than equality between neighboring bursts.

\begin{figure}[h]
    \centerline{\includegraphics[width=0.27\textwidth]{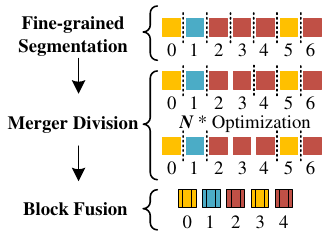}}
    \caption{Adaptive burst grouping uses historical local-pattern matches to validate candidate traffic groups.}
    \label{fig:traffic_divide}
\end{figure}

\paragraph{Historical Pattern Validation} Bursts from concurrent website visits also recur next to one another, making adjacency frequency insufficient to establish a shared website origin. ABS validates Burst-BPE proposals against historical local patterns before accepting a group (Figure~\ref{fig:traffic_divide}). For proposed group $g$ and historical group $h$, the matrix distance is
\begin{equation}
\label{equ:burstfea_sim}
\begin{aligned}
\delta_{jk}(g,h)
  &=\|\widetilde{\mathbf m}_{g,j}
       -\widetilde{\mathbf m}_{h,k}\|_2^2,\\
d_M(g,h)
  &=\frac{1}{|\Pi^\star|}
    \sum_{(j,k)\in\Pi^\star}\delta_{jk}(g,h).
\end{aligned}
\end{equation}
The vectors $\widetilde{\mathbf m}$ are log-transformed and normalized by fixed channel scales estimated from training traffic. The path $\Pi^\star$ minimizes the accumulated multivariate DTW cost. Normalizing by path length permits comparisons between groups of different durations, while alignment accommodates shifts in local activity.
A Burst-BPE traffic group is accepted when its nearest historical match has distance at most $\lambda_b$. Otherwise, the constituent bursts receive separate assignments. Previously assembled candidate sequences refresh the historical groups (Section~\ref{sec:bfrl3}), allowing segmentation to follow recurring patterns in newly observed traffic. The disentangler receives the accepted group's matrix features and ordered packet membership.
Grouping trades assignment decisions for feature extraction and historical comparison. If $B$ original bursts produce $G$ accepted groups and individual bursts, the assignment policy is invoked $G$ times, with
\begin{equation}
\label{eq:grouping_decision_bound}
 \left\lceil\frac{B}{L_{\max}}\right\rceil\leq G\leq B.
\end{equation}
For fixed feature channels, matching traffic groups of $T_g$ and $T_h$ slots evaluates a DTW grid with $T_gT_h$ cells. The sequence reduction consequently saves policy evaluations while introducing matrix-matching work. The reduction in website-attribution cost depends on the recurrence of burst groups and the number of historical traffic patterns compared.

\subsection{Sequential Traffic Disentanglement}
\label{sec:bfrl3}
\begin{figure}[htbp]
    \centerline{\includegraphics[width=0.5\textwidth]{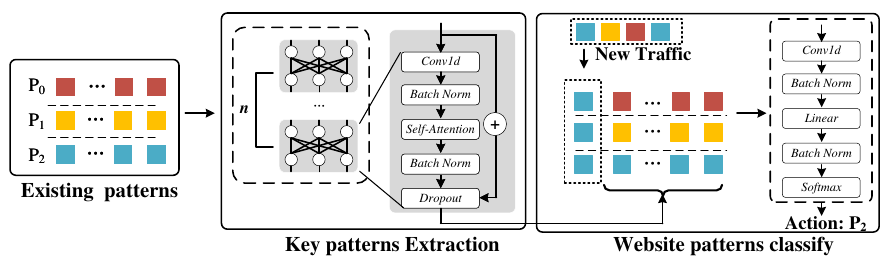}}
    \caption{The network architecture of the traffic disentangler includes local pattern encoding and website pattern segmentation.}
    \label{fig:actor}
\end{figure}

\paragraph{Traffic Disentangler} Local burst similarity leaves website-fragment attribution ambiguous under interleaving. Unravel performs sequential traffic disentanglement through online reinforcement learning with environmental supervision. A traffic disentangler assigns fragments to candidate website sequences, while a pattern evaluator combines historical local-pattern rewards with the predicted long-term reward of website-pattern reconstruction to guide adaptation to changing traffic.
To attribute incoming traffic, state $s_t$ combines burst features with $K$ candidate website sequences. The policy $\pi_\theta(a\mid s_t)$ predicts burst-to-website assignment probabilities. Training samples candidate website sequences from this distribution, while detection assigns the burst to the sequence with the highest attribution probability
\begin{equation}
\label{eq:actor_t_p}
\begin{cases}
 a_t\sim\pi_\theta(\cdot\mid s_t), & \text{during training},\\
 a_t=\displaystyle\operatorname*{arg\,max}_{1\leq k\leq K}
       \pi_\theta(k\mid s_t), & \text{during detection}.
\end{cases}
\end{equation}
Candidate indices represent assembly destinations independently of website labels, so changes to the monitored set do not alter the policy's output structure.
To preserve website traffic order, group $g_t$ is appended to candidate $c_t^{(a_t)}$ without reordering its packets, giving
\begin{equation}
\label{eq:assembly_transition}
c_{t+1}^{(k)}=
\begin{cases}
c_t^{(k)}\mathbin{\Vert}g_t, & k=a_t,\\
c_t^{(k)}, & k\ne a_t,
\end{cases}
\end{equation}
where $\Vert$ denotes ordered concatenation. Each candidate is therefore a subsequence of the observed traffic, and successive assignments recover the temporal relationships used for website matching. The configured capacity $K$ bounds the number of concurrently reconstructed website sequences without specifying which websites are active.
To extract assignment evidence from both local activity and sequence context, the disentangler combines a local pattern encoder with an assignment head (Figure~\ref{fig:actor}). The encoder contains $N$ blocks of one-dimensional convolution, two batch-normalization layers with ReLU, and self-attention. Convolution extracts local traffic features~\cite{rahman2019tik,sirinam2018deep}, while attention captures relationships among bursts in candidate sequences~\cite{vaswani2017attention,deng2023robust}.
The assignment head combines the candidate features with the incoming burst through a Conv1d layer, two batch-normalization layers with ReLU, and a linear softmax output. The assignment head therefore evaluates burst-to-website compatibility from both local traffic activity and the preceding website sequence.

\begin{figure}[htbp]
    \centerline{\includegraphics[width=0.45\textwidth]{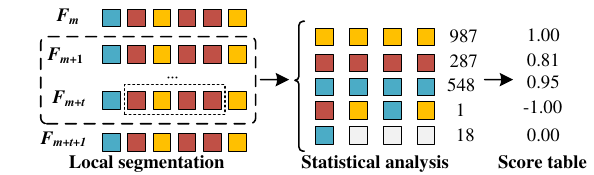}}
    \caption{The local pattern memory (LPM) records historical local patterns and occurrence frequencies.}
    \label{fig:score_table}
\end{figure}

\paragraph{Pattern Evaluator} Website sequences with similar local matches diverge as subsequent fragments arrive. The evaluator combines a local pattern memory (LPM) for immediate matching feedback with an assembly value network (AVN) for cumulative reward prediction. The cumulative estimate evaluates fragment attribution against subsequent website-pattern reconstruction.
Complete reference patterns under current conditions are unavailable for scoring each assembly. LPM instead divides historical client traffic into sliding windows, counts recurring patterns, and normalizes the counts into scores $w(f)$ stored in memory $\mathcal{M}_{\mathrm{loc}}$ (Figure~\ref{fig:score_table}). For constructed pattern $f_c$, eligible historical matches form
\begin{equation}
\label{equ:score_each}
\begin{aligned}
\mathcal{C}(f_c)
 &=\{f\in\mathcal{M}_{\mathrm{loc}}\mid
          \mathcal{F}_b(f,f_c)>\lambda_s\},\\
f^\star
 &=\operatorname*{arg\,max}_{f\in\mathcal{C}(f_c)}
       \mathcal{F}_b(f,f_c).
\end{aligned}
\end{equation}
The matching function $\mathcal{F}_b$ uses longest common subsequence (LCS) similarity~\cite{hunt1977fast}, and $f^\star$ is defined only when $\mathcal{C}(f_c)$ is nonempty. The reward combines match similarity with historical frequency
\begin{equation}
\label{equ:score_f}
r_t=
\begin{cases}
 w(f^\star)\,\mathcal{F}_b(f^\star,f_c),
       & \mathcal{C}(f_c)\ne\varnothing,\\
 -1, & \mathcal{C}(f_c)=\varnothing.
\end{cases}
\end{equation}
Historical-window frequencies include recurring interleaved traffic, so a high local reward alone does not establish a single-website pattern.
For candidate $k$, $f_{c,t}^{(k)}=c_t^{(k)}\mathbin{\Vert}g_t$ yields historical match $f_t^{\star(k)}$ and reward $r_t^{(k)}$ through Equations~\ref{equ:score_each}--\ref{equ:score_f}. The factors $w(f_t^{\star(k)})$ and $\mathcal F_b(f_t^{\star(k)},f_{c,t}^{(k)})$ measure recurrence and website-sequence agreement, respectively. For competing website attributions $i$ and $j$, AVN evaluates $Q_{\min}(s_t,i)$ and $Q_{\min}(s_t,j)$ to account for subsequent reconstruction rewards beyond the immediate local matches.
In Equation~\ref{eq:burst_bpe}, $C_r(u,v)$ selects burst groups independently of candidate index $k$, whereas $r_t^{(k)}$ depends on the post-assignment sequence $f_{c,t}^{(k)}$. Burst recurrence therefore determines the policy input $g_t$, while candidate-specific rewards evaluate its website attribution.

\begin{figure}[htbp]
    \centerline{\includegraphics[width=0.48\textwidth]{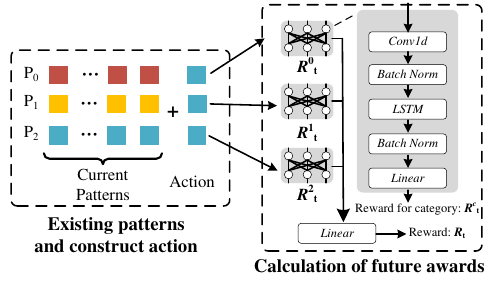}}
    \caption{The pattern evaluator network computes the expected future reward for the current patterns and construction actions.}
    \label{fig:critic}
\end{figure}

Immediate LPM scores do not estimate whether an assignment supports later reconstruction. AVN combines the incoming burst features and action $a_t$ with each candidate sequence in $s_t$, then applies a Conv1d layer, two batch-normalization layers with ReLU, an LSTM~\cite{hochreiter1997long}, and a linear layer to obtain per-candidate scores (Figure~\ref{fig:critic}). A final linear transformation aggregates the scores into an action-value estimate $Q_{\phi_i}(s_t,a_t)$. Local feature extraction and recurrent sequence modeling allow AVN to estimate rewards across subsequent assignments.
To limit optimistic value estimates, we use two value networks and take the smaller prediction~\cite{haarnoja2018soft}
\begin{equation}
\label{eq:Q_2fun}
 Q_{\min}(s,a)=\min_{i\in\{1,2\}}Q_{\phi_i}(s,a).
\end{equation}
For a nonterminal fragment assignment, the target combines the immediate match reward with the estimated return from subsequent website reconstruction
\begin{equation}
\label{eq:Q_fun}
\begin{aligned}
 y_t=r_t+\gamma\bigl[
   &\min_{i\in\{1,2\}}Q_{\phi_i'}(s_{t+1},a_{t+1})\\
   &-\alpha\log\pi_\theta(a_{t+1}\mid s_{t+1})\bigr],
\end{aligned}
\end{equation}
where $a_{t+1}\sim\pi_\theta(\cdot\mid s_{t+1})$, $\phi_i'$ denotes target-network parameters, $\gamma$ controls the contribution of subsequent fragment-assignment rewards, and $\alpha$ weights policy entropy. The target incorporates subsequent assembly feedback instead of relying exclusively on the current historical match.

\paragraph{Online Policy Optimization} Network variation changes the burst-to-website relationships learned from earlier traffic. We alternate policy and evaluator updates using observed transitions in replay buffer $\mathcal{D}$, following soft actor-critic learning~\cite{haarnoja2018soft}. The policy objective balances predicted cumulative rewards with exploration, sampling states from $\mathcal{D}$ and actions from $\pi_\theta$
\begin{equation}
\label{eq:actor_pri}
\mathcal{L}_{\mathrm{policy}}(\theta)
 =\mathbb{E}_{\mathcal{D},\pi_\theta}\!\left[
   \alpha\log\pi_\theta(a\mid s)-Q_{\min}(s,a)
  \right].
\end{equation}
A further consistency term compares an anchor reconstruction $p_a$ with positive pattern $p_p$ and negative pattern $p_n$
\begin{equation}
\label{eq:actor_resopt}
\begin{aligned}
\mathcal{L}_{\mathrm{cons}}(p_a,p_p,p_n)
 ={}&\mathcal{F}_d(p_a,p_p)\\
    &-\mathcal{F}_d(p_a,p_n)+\sigma_c.
\end{aligned}
\end{equation}
The margin parameter is $\sigma_c$. Pattern comparisons use the bidirectional LCS score
\begin{equation}
\label{eq:actor+resdis}
 \mathcal{F}_d(p_i,p_j)
 =\frac{\ell_{\leftrightarrow}(p_i,p_j)}
        {u_{\leftrightarrow}(p_i,p_j)},
\end{equation}
where $\ell_{\leftrightarrow}$ denotes the combined forward and reverse LCS length and $u_{\leftrightarrow}$ denotes the total number of distinct traffic-pattern symbols in the corresponding forward and reverse comparisons. The policy update combines Equations~\ref{eq:actor_pri} and~\ref{eq:actor_resopt}.

The evaluator learns cumulative reward estimates by minimizing prediction error against the website-assembly reward target $y_t$
\begin{equation}
\label{eq:critic_loss}
 \mathcal{L}_{Q}(\phi_i)
 =\mathbb{E}_{\mathcal{D}}\!\left[
    \bigl(Q_{\phi_i}(s_t,a_t)-y_t\bigr)^2
   \right],\qquad i\in\{1,2\}.
\end{equation}
Target parameters track the value networks through a weighted update
\begin{equation}
\label{eq:model_update}
 \phi_i'\leftarrow\tau\phi_i+(1-\tau)\phi_i',
 \qquad 0<\tau\leq1.
\end{equation}
Online updates adapt the burst-attribution policy to the website traffic observed during reconstruction. The target update smooths changes in the evaluator's training targets, reducing the effect of abrupt value-network updates.
Transitions $(s_t,a_t,r_t,s_{t+1})$ link fragment assignments to subsequent website reconstruction, guiding the policy toward candidate sequences with higher estimated cumulative reward.

\subsection{Embedding-Based Website Fingerprinting}
\label{sec:bfrl4}
\paragraph{Offline Embedding Learning} Website identification follows traffic-pattern reconstruction. Unravel learns a similarity embedding space offline and compares online pattern baselines with target website embeddings to identify monitored websites.
Website identification depends on preserving traffic structure while distinguishing patterns from different websites. We train a Siamese autoencoder on pairs of reconstructed patterns, sharing encoder $E_\psi$ and decoder $D_\omega$ parameters between the two branches. Both the encoder and decoder consist of fully connected layers. For branch $k\in\{i,j\}$, the encoder produces a traffic embedding and the decoder reconstructs the pattern
\begin{equation}
\label{eq:embedding_encoding}
 \mathbf{z}_k=E_\psi(p_k),\qquad
 \widehat{p}_k=D_\omega(\mathbf{z}_k).
\end{equation}
Training pairs belong to the same website or different websites. Reconstruction error and contrastive loss are optimized jointly
\begin{equation}
\label{eq:embedding_loss}
\begin{aligned}
\mathcal{L}_{\mathrm{emb}}(\psi,\omega)
 =\mathbb{E}_{(p_i,p_j,y_{ij})\sim\mathcal{P}}\Bigl[
  &\sum_{k\in\{i,j\}}\ell_{\mathrm{rec}}(p_k,\widehat{p}_k)\\
  &+\beta\ell_{\mathrm{con}}(\mathbf{z}_i,\mathbf{z}_j,y_{ij})\Bigr].
\end{aligned}
\end{equation}
In training-pair distribution $\mathcal P$, $y_{ij}$ indicates matching website identities and $\beta$ weights contrastive loss. Reconstruction preserves traffic information, while contrastive learning draws same-website patterns together and separates different websites in the similarity embedding space.

\begin{figure}[htbp]
    \centerline{\includegraphics[width=0.5\textwidth]{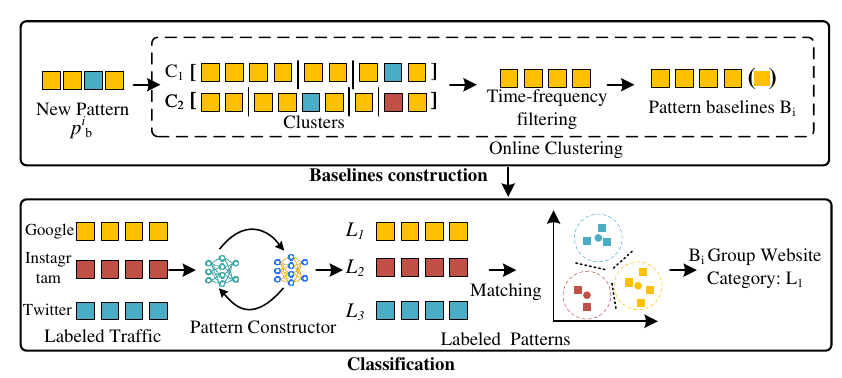}}
    \caption{Online clustering maintains representative traffic patterns for subsequent website identification in the learned embedding space.}
    \label{fig:baseline_con}
\end{figure}

\paragraph{Online Baseline Construction} Individual reconstructions vary as new fragments arrive, making a single observation an unstable reference for matching. We cluster reconstructed patterns online and select representative patterns as baselines (Figure~\ref{fig:baseline_con}). Sequence similarity determines baseline membership without website labels, so recurring website traffic updates the groups as observations accumulate.
Algorithm~\ref{alg:baseline} compares each new pattern $p$ with group representative $c_G$ through Levenshtein edit distance $d_{\mathrm{lev}}(p,c_G)$~\cite{haldar2011levenshtein}. The pattern joins the nearest group when its distance to the representative is at most $\lambda_c$. Otherwise, a new group is created. Groups with average pairwise distance above $\lambda_d$ are re-partitioned, and groups with fewer than $\lambda_t$ occurrences are filtered from the baselines. Maintaining recurring groups accommodates pattern variation while limiting the influence of infrequent observations.

\begin{algorithm}[t]
 \caption{Online pattern baseline clustering (DC)}
 \label{alg:baseline}
 \begin{algorithmic}[1]
  \REQUIRE New pattern $p$, existing groups $\mathcal{B}$
  \ENSURE Updated groups $\mathcal{B}'$
  \STATE Select representative $c_G$ for each $G\in\mathcal{B}$
  \STATE $G^\star\gets\operatorname*{arg\,min}_{G\in\mathcal{B}}d_{\mathrm{lev}}(p,c_G)$
  \IF{$d_{\mathrm{lev}}(p,c_{G^\star})>\lambda_c$}
   \STATE $\mathcal{B}\gets\mathcal{B}\cup\{\{p\}\}$
  \ELSE
   \STATE $G^\star\gets G^\star\cup\{p\}$
   \STATE Compute average pairwise distance $\bar{d}(G^\star)$
   \IF{$\bar{d}(G^\star)>\lambda_d$}
    \STATE $\mathcal{B}\gets\mathcal{B}\setminus\{G^\star\}$
    \FORALL{$q\in G^\star$}
     \STATE $\mathcal{B}\gets\operatorname{DC}(q,\mathcal{B})$
    \ENDFOR
   \ENDIF
  \ENDIF
  \STATE Filter groups with fewer than $\lambda_t$ occurrences
  \STATE $\mathcal{B}'\gets\mathcal{B}$
  \RETURN $\mathcal{B}'$
 \end{algorithmic}
\end{algorithm}

\paragraph{Embedding-Based Identification} Baseline groups describe recurring traffic patterns but do not identify monitored websites. We encode representative pattern $f_c$ and compare the embedding with labeled references $f_L$ for labels $L$ in monitored set $\mathcal{W}$
\begin{equation}
\label{eq:model_res}
 \widehat{L}(f_c)
 =\operatorname*{arg\,min}_{L\in\mathcal{W}}
   d_{\mathcal{Z}}\!\left(E_\psi(f_c),E_\psi(f_L)\right).
\end{equation}
The function $d_{\mathcal{Z}}$ measures distance in the learned embedding space. Encoding partial website patterns as bursts arrive supports reference comparison before the complete traffic sequence is observed. A new monitored website enters the reference set through embeddings of its labeled traffic patterns. The trained encoder and construction policy remain reusable across monitored sets.
With $N_{\mathrm{ref}}$ reference patterns of dimension $d$, website-reference matching stores $N_{\mathrm{ref}}d$ values and performs one encoder pass plus $N_{\mathrm{ref}}$ comparisons per candidate. Multiple references per website increase matching cost without expanding the monitored label set.

\section{Evaluation}
We compare Unravel with seven WF attacks using public datasets and collected multi-tab browsing traffic. The evaluation addresses five research questions.
\begin{enumerate}[label=\textbf{RQ\arabic*.},leftmargin=3em]
    \item How accurately does Unravel identify websites under \textbf{unmonitored traffic and increasing concurrency}?
    \item How do \textbf{burst assignment and reward feedback} contribute to identification, and how well do reconstructed patterns distinguish websites?
    \item How resilient is identification to \textbf{packet delays, capture loss, and WF defenses}?
    \item What are the \textbf{training, inference, and memory costs} of online adaptation?
    \item How much \textbf{observed traffic} is needed for effective early identification during browsing replay?
\end{enumerate}

\subsection{Experimental Setup}
\label{sec:setup}
\paragraph{Implementation} Unravel is implemented using PyTorch 2.4 and CUDA 11.8. Traffic metadata is extracted using Zeek 7.1~\cite{zeek}, with more than 1200 lines of script. Experiments run on Ubuntu 20.04 with 128 GB of RAM, an Intel Xeon Gold 5218 processor, and an NVIDIA Quadro RTX 5000 GPU. Network hyperparameters and their sensitivity are detailed in Appendix~\ref{app:parameter}. We use 10-fold cross-validation and average performance across folds.

\paragraph{Datasets} We evaluate the performance of baseline methods using public traffic datasets. In addition, we collect an automated multi-tab browsing dataset spanning multiple collection nodes and months. Given the lack of publicly available real-world complex defective datasets, we introduce representative defects~\cite{deng2024robust,sirinam2018deep}~\cite{holland2020regulator,shen2024real}~\cite{juarez2014critical} into both public datasets and our collected real-world datasets to evaluate under complex environmental conditions. Construction details for the perturbed and collected datasets are provided in Appendix~\ref{app:dataset}.
\begin{table*}[tb]
    \centering
    \caption{Experimental results for Unravel and comparison models in closed-world datasets. All metrics are reported in percent.}
    \label{tab:env_closed}
    \begin{tabular}{c|cccc|cccc|cccc}
        \toprule
            \multirow{2}{*}{\textbf{Model}}& \multicolumn{4}{c|}{\textbf{Deep Fingerprinting Datasets}} & \multicolumn{4}{c|}{\textbf{Multitab-WF-Datasets}} & \multicolumn{4}{c}{\textbf{WF Datasets}} \\ \cmidrule(lr){2-5}  \cmidrule(lr){6-9}  \cmidrule(lr){10-13}  
            & \textbf{Precision}  & \textbf{Recall} & \textbf{F1-score} & \textbf{AUC} & \textbf{Precision}         & \textbf{Recall}        & \textbf{F1-score}         & \textbf{AUC}        & \textbf{Precision}       & \textbf{Recall}       & \textbf{F1-score}        & \textbf{AUC}       \\ 
        \midrule
            AWF           & 31.38        & 30.38        & 30.87        & 50.94       & 22.49      & 28.70      & 21.01     & 22.11     & 25.67    & 25.59    & 25.63    & 25.58    \\
            Tik-Tok       & 62.69        & 62.78        & 62.73        & 62.72       & 26.29      & 35.60      & 28.79     & 27.91     & 33.92    & 34.02    & 33.97    & 34.01    \\
            DF            & 75.28        & 75.48        & 75.12        & 75.21       & 50.31      & 60.10      & 52.91     & 57.39     & 67.17    & 54.97    & 60.46    & 64.02    \\
            ARES          & 77.83        & 77.66        & 77.74        & 77.75       & 82.73      & 82.65     & 82.69     & 82.71     & 79.23    & 79.25    & 79.24    & 79.25    \\
            Var-CNN       & 77.63        & 77.61        & 77.62        & 77.63       & 83.64      & 80.78     & 81.21     & 83.57     & 76.87    & 40.02    & 52.63    & 63.97    \\
            RF            & 82.62        & 82.70         & 82.66        & 82.65       & 91.34      & 92.34     & 90.41     & 92.88     & 81.07    & 80.99    & 81.03    & 81.03    \\
            Holmes        & 93.74        & 93.67        & 93.70         & 93.70        & 90.87      & 90.83     & 90.85     & 90.85     & 87.69    & 87.67    & 87.68    & 87.67    \\
            \textbf{Unravel} & \textbf{99.05}        & \textbf{99.00}         & \textbf{99.03}        & \textbf{99.02}       & \textbf{99.73}      & \textbf{99.73}     & \textbf{99.73}     & \textbf{99.73}     & \textbf{99.37}    & \textbf{99.37}    & \textbf{99.37}    & \textbf{99.37}    \\ 
        \bottomrule
    \end{tabular}
\end{table*}
\begin{enumerate}[leftmargin=0.7\parindent]
    \item[$\bullet$] \textbf{Deep Fingerprinting Datasets}~\cite{sirinam2018deep}: This dataset provides a comprehensive collection of Tor traffic traces, including data from the top 95 Alexa websites~\cite{alexa_top_global_site}, with 1000 instances per site for closed-world evaluation. It also includes over 40000 open-world website traces from the Alexa Top 50000, excluding the top 100 sites.
    \item[$\bullet$] \textbf{Multitab-WF-Datasets}~\cite{deng2025towards}: This dataset contains Tor traffic traces of multi-tab browsing sessions in closed-world and open-world scenarios. In the closed-world setting, it includes 2--5 tabs from top Alexa 100 websites, with multiple combinations and 20 instances per combination. For the open-world scenario, it combines one unmonitored website with $k-1$ monitored ones, using 20000 Alexa-ranked websites excluding the top 100.
    \item[$\bullet$] \textbf{WF Datasets}~\cite{juarez2016toward}: This dataset contains network traffic traces collected via Tor, with multiple instances per website. The closed-world subset includes traffic traces from the top 100 Alexa-ranked websites, while the open-world subset comprises traces from the top 35000 Alexa-ranked websites.
    \item[$\bullet$] \textbf{Multitab-WF-Datasets with delay perturbations}: This dataset incorporates packet delay perturbations to simulate realistic network fluctuations.
    \item[$\bullet$] \textbf{Multitab-WF-Datasets with capture loss}: Packet loss is applied to this dataset to simulate incomplete traffic capture in real-world data collection environments, which can result from high network load, non-cooperative hosts, and other practical limitations.
    \item[$\bullet$] \textbf{Multitab-WF-Datasets with defense transformations}: This dataset encompasses three distinct types of website fingerprinting defenses, each embodying a major defense strategy: packet padding, traffic regularization, and website anonymization.
    \item[$\bullet$] \textbf{Collected Multitab-WF-Datasets}: We collected an automated browsing dataset, which includes traffic from randomly accessed websites among the Alexa Top 1000, to evaluate the model's performance on handling actual pcap-based network traffic.
    \item[$\bullet$] \textbf{Collect-Datasets with defects}: The realistic-flaw traffic dataset is constructed by applying noise injection, packet loss, defense mechanisms (WTF-PAD, RegulaTor, Palette, chosen uniformly), and original untreated traffic with equal probability.
\end{enumerate}

\paragraph{Baseline} We select seven WF attacks as comparison methods, including both machine learning-based and deep learning-based methods. Among these, some attacks are designed for single-label classification. We adapt them to output multi-label classifications and optimize them using a multi-label loss function. The attacks are listed as follows.

\begin{enumerate}[leftmargin=0.7\parindent]
    \item[$\bullet$] \textbf{AWF} learns Tor website fingerprints using deep neural networks~\cite{rimmer2017automated}.
    \item[$\bullet$] \textbf{DF} applies a convolutional network to packet-direction sequences~\cite{sirinam2018deep}.
    \item[$\bullet$] \textbf{Tik-Tok} combines packet direction with directional timing~\cite{rahman2019tik}.
    \item[$\bullet$] \textbf{Var-CNN} uses dilated causal convolutions over direction and timing features~\cite{bhat2018var}.
    \item[$\bullet$] \textbf{RF} extracts fingerprints from Traffic Aggregation Matrices using a CNN~\cite{shen2023subverting}.
    \item[$\bullet$] \textbf{ARES} identifies concurrent websites through multi-label classification of local traffic patterns~\cite{deng2025towards}.
    \item[$\bullet$] \textbf{Holmes} performs early-stage WF using adaptive augmentation and contrastive learning~\cite{deng2024robust}.
\end{enumerate}

\paragraph{Metrics} We report the following ranking and label-based metrics:
\begin{enumerate}
    \item[$\bullet$] \textbf{Multi-Label Metrics:} To evaluate performance on multi-label website fingerprinting datasets, where a single session involves multiple website traffic, we employ three widely-used multi-label classification metrics: AUC~\cite{ling2003auc}, P@$k$, and MAP@$k$ \cite{liu2017deep}. AUC provides an overall assessment of ranking quality across all possible thresholds, while P@$k$ and MAP@$k$ explicitly measure the ability to correctly identify the top-$k$ most likely visited websites, aligning with practical deployment scenarios where only a ranked list of top candidates is examined.
    \item[$\bullet$] \textbf{Label-Based Metrics:} We report precision, recall, F1-score, and AUC in the result tables. Ranking experiments report AUC, P@$k$, and MAP@$k$.
\end{enumerate}

\subsection{RQ1. Identification Performance}
\subsubsection{Closed-World Identification}
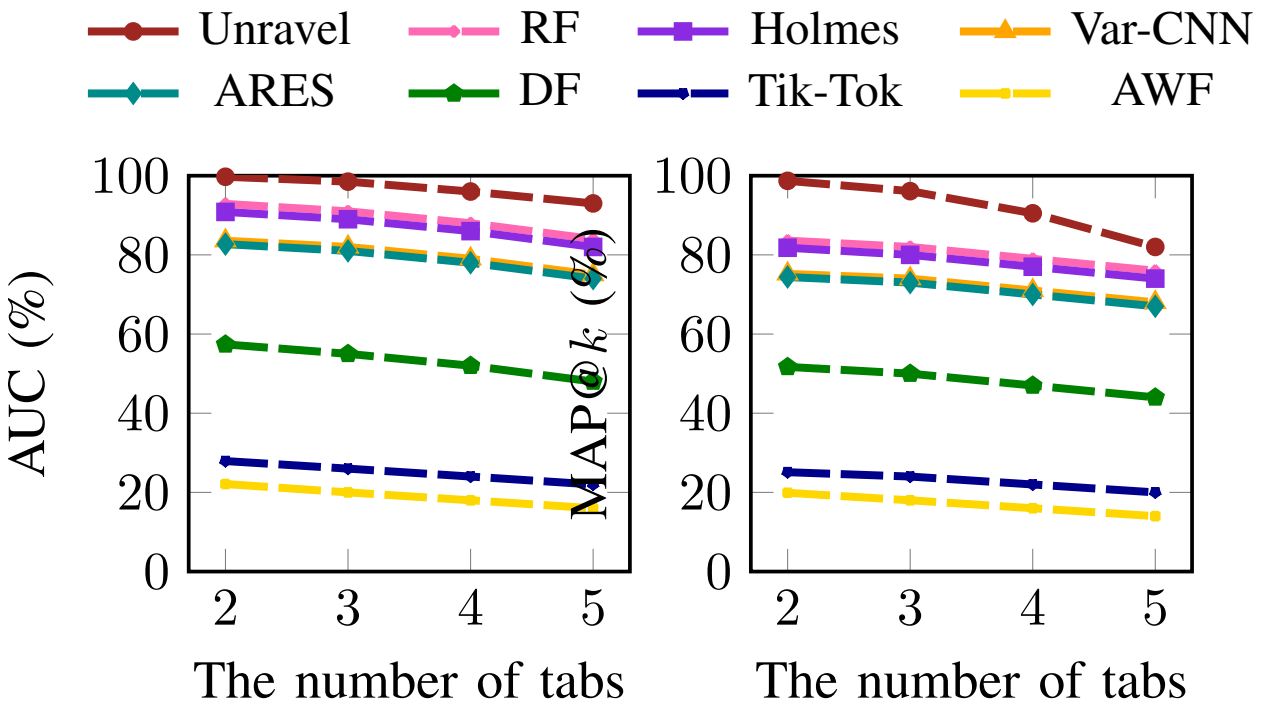
\begin{figure}[tbp]
    \centering
    \begin{tikzpicture}
        \begin{groupplot}[
            group style={
                group size=2 by 1,
                horizontal sep=0.8cm,
            },
            width=4.5cm, height=4.2cm,
            xlabel={The number of tabs},
            xtick={2,3,4,5},
            grid=none,
            axis line style={line width=0.7pt},
            major grid style={line width=0.8pt},
            legend style={
                at={(1.1,1.1)},     
                anchor=south,
                draw=none,
                font=\small,
                legend columns=4,
                column sep=1pt,     
                /tikz/every even column/.append style={column sep=8pt}, 
            },
        ]
        
        \nextgroupplot[ylabel={AUC (\%)}, yticklabel={\pgfmathparse{100*\tick}\pgfmathprintnumber[fixed,precision=0]{\pgfmathresult}}, ymin=0, ymax=1.0]
        \addplot[line width=1.5pt, bfrl, dash pattern=on 8pt off 2pt, mark=*, mark options={fill=bfrl,mark size=1pt,solid} ] coordinates {(2,0.9973)(3,0.985)(4,0.96)(5,0.93)};
        \addlegendentry{Unravel}
        
        \addplot[line width=1.5pt, rf, dash pattern=on 8pt off 2pt, mark=x, mark options={fill=rf,mark size=1pt,solid}] coordinates {(2,0.9288)(3,0.91)(4,0.88)(5,0.84)};
        \addlegendentry{RF}
        
        \addplot[line width=1.5pt, holmes, dash pattern=on 8pt off 2pt, mark=square*, mark options={fill=holmes,mark size=1pt,solid}] coordinates {(2,0.9085)(3,0.89)(4,0.86)(5,0.82)};
        \addlegendentry{Holmes}
        
        \addplot[line width=1.5pt, varcnn, dash pattern=on 8pt off 2pt, mark=triangle*, mark options={fill=varcnn,mark size=1pt,solid}] coordinates {(2,0.8357)(3,0.82)(4,0.79)(5,0.75)};
        \addlegendentry{Var-CNN}
        
        \addplot[line width=1.5pt, ares, dash pattern=on 8pt off 2pt, mark=diamond*, mark options={fill=ares,mark size=1pt,solid}] coordinates {(2,0.8271)(3,0.81)(4,0.78)(5,0.74)};
        \addlegendentry{ARES}
        
        \addplot[line width=1.5pt, df, dash pattern=on 8pt off 2pt, mark=pentagon*, mark options={fill=df,mark size=1pt,solid}] coordinates {(2,0.5739)(3,0.55)(4,0.52)(5,0.48)};
        \addlegendentry{DF}
        
        \addplot[line width=1.5pt, tiktok, dash pattern=on 8pt off 2pt, mark=star, mark options={fill=tiktok,mark size=1pt,solid}] coordinates {(2,0.2791)(3,0.26)(4,0.24)(5,0.22)};
        \addlegendentry{Tik-Tok}
        
        \addplot[line width=1.5pt, awf, dash pattern=on 8pt off 2pt, mark=+, mark options={fill=awf,mark size=1pt,solid}] coordinates {(2,0.2211)(3,0.20)(4,0.18)(5,0.16)};
        \addlegendentry{AWF}
        
        \nextgroupplot[ylabel={MAP@$k$ (\%)}, yticklabel={\pgfmathparse{100*\tick}\pgfmathprintnumber[fixed,precision=0]{\pgfmathresult}}, ymin=0, ymax=1] 
        \addplot[line width=1.5pt, bfrl, dash pattern=on 8pt off 2pt, mark=*, mark options={fill=bfrl,mark size=1pt,solid} ] coordinates {(2,0.987)(3,0.961)(4,0.905)(5,0.82)}; 
        \addplot[line width=1.5pt, rf, dash pattern=on 8pt off 2pt, mark=x, mark options={fill=rf,mark size=1pt,solid}] coordinates {(2,0.836)(3,0.82)(4,0.79)(5,0.76)}; 
        \addplot[line width=1.5pt, holmes, dash pattern=on 8pt off 2pt, mark=square*, mark options={fill=holmes,mark size=1pt,solid}] coordinates {(2,0.818)(3,0.80)(4,0.77)(5,0.74)}; 
        \addplot[line width=1.5pt, varcnn, dash pattern=on 8pt off 2pt, mark=triangle*, mark options={fill=varcnn,mark size=1pt,solid}] coordinates {(2,0.752)(3,0.74)(4,0.71)(5,0.68)}; 
        \addplot[line width=1.5pt, ares, dash pattern=on 8pt off 2pt, mark=diamond*, mark options={fill=ares,mark size=1pt,solid}] coordinates {(2,0.744)(3,0.73)(4,0.70)(5,0.67)}; 
        \addplot[line width=1.5pt, df, dash pattern=on 8pt off 2pt, mark=pentagon*, mark options={fill=df,mark size=1pt,solid}] coordinates {(2,0.517)(3,0.50)(4,0.47)(5,0.44)}; 
        \addplot[line width=1.5pt, tiktok, dash pattern=on 8pt off 2pt, mark=star, mark options={fill=tiktok,mark size=1pt,solid}] coordinates {(2,0.251)(3,0.24)(4,0.22)(5,0.20)};
        \addplot[line width=1.5pt, awf, dash pattern=on 8pt off 2pt, mark=+, mark options={fill=awf,mark size=1pt,solid}] coordinates {(2,0.199)(3,0.18)(4,0.16)(5,0.14)}; 
        \end{groupplot}
    \end{tikzpicture}
    \caption{AUC and MAP@$k$ as the active tab count increases in the closed world.}
    \label{fig:close-wd-multi-tab}
\end{figure}

Table~\ref{tab:env_closed} reports label-based scores across three datasets, and Figure~\ref{fig:close-wd-multi-tab} varies the number of active tabs. Unravel has the highest tabulated F1-score and AUC. On the Deep Fingerprinting dataset, its F1-score is 99.03\% versus 93.70\% for Holmes, a difference of 5.33 points. On Multitab-WF, its AUC is 99.73\% versus 92.88\% for RF, the strongest AUC baseline in that column, a difference of 6.85 points. On the WF dataset, its AUC is 99.37\% versus 87.67\% for Holmes, a difference of 11.70 points.

The multi-tab curves show lower AUC and MAP@$k$ as tab count increases. Unravel's closed-world AUC decreases from 99.73\% with two tabs to 93.00\% with five tabs; its reported MAP@$k$ decreases from 98.70\% to 82.00\%. Thus, the leading score does not eliminate the cost of additional interleaving.

The closed-world tab sweep separates concurrency from the presence of unknown website classes. All visits belong to the monitored set, yet increasing overlap still reduces identification quality. The decline in MAP@$k$ further indicates that discriminating the most relevant websites becomes harder even when overall ranking remains strong. For multi-tab WF, knowing the candidate website set therefore does not remove the ambiguity introduced by overlapping page loads.

\subsubsection{Open-World Identification}
\begin{table*}[tb]
    \centering
    \caption{Experimental results for Unravel and comparison models in open-world datasets. All metrics are reported in percent.}
    \label{tab:env_open}
    \begin{tabular}{c|cccc|cccc|cccc}
        \toprule
            \multirow{2}{*}{\textbf{Model}}& \multicolumn{4}{c|}{\textbf{Deep Fingerprinting   Datasets}} & \multicolumn{4}{c|}{\textbf{Multitab-WF-Datasets}} & \multicolumn{4}{c}{\textbf{WF Datasets}} \\ \cmidrule(lr){2-5}  \cmidrule(lr){6-9}  \cmidrule(lr){10-13}  
            & \textbf{Precision}  & \textbf{Recall} & \textbf{F1-score} & \textbf{AUC} & \textbf{Precision}         & \textbf{Recall}        & \textbf{F1-score}         & \textbf{AUC}        & \textbf{Precision}       & \textbf{Recall}       & \textbf{F1-score}        & \textbf{AUC}       \\ 
        \midrule
            AWF           & 43.96        & 43.88        & 43.92        & 43.95       & 46.10       & 46.04     & 46.07     & 46.05     & 45.58    & 45.55    & 45.56    & 45.55    \\
            Tik-Tok       & 59.39        & 59.31        & 59.35        & 59.30        & 53.40       & 53.27     & 53.33     & 53.33     & 54.06    & 54.12    & 54.09    & 54.07    \\
            DF            & 64.79        & 64.75        & 64.77        & 64.79       & 58.44      & 58.40      & 58.42     & 58.44     & 58.87    & 58.85    & 58.86    & 58.84    \\
            ARES          & 70.18        & 70.10         & 70.14        & 70.15       & 63.52      & 63.51     & 63.51     & 63.53     & 64.09    & 64.05    & 64.07    & 64.03    \\
            Var-CNN       & 75.56        & 75.72        & 75.64        & 75.68       & 68.31      & 68.36     & 68.33     & 68.33     & 69.00      & 68.94    & 68.97    & 68.96    \\
            RF            & 81.20         & 81.17        & 81.18        & 81.18       & 73.74      & 73.67     & 73.70      & 73.71     & 74.34    & 74.32    & 74.33    & 74.32    \\
            Holmes        & 86.88        & 86.90         & 86.89        & 86.91       & 78.45      & 78.46     & 78.45     & 78.43     & 78.93    & 78.89    & 78.91    & 78.91    \\
            \textbf{Unravel} & \textbf{92.36}        & \textbf{92.42}        & \textbf{92.39}        & \textbf{92.40}        & \textbf{93.46}      & \textbf{93.43}     & \textbf{93.45}     & \textbf{93.45}     & \textbf{93.76}    & \textbf{93.83}    & \textbf{93.80}     & \textbf{93.79}    \\ 
        \bottomrule
    \end{tabular}
\end{table*}
Table~\ref{tab:env_open} reports Unravel F1-scores of 92.39\%, 93.45\%, and 93.80\% on the Deep Fingerprinting, Multitab-WF, and WF datasets. Relative to Holmes, the corresponding absolute differences are 5.50, 15.00, and 14.89 points. The AUC differences are 5.49, 15.02, and 14.88 points.

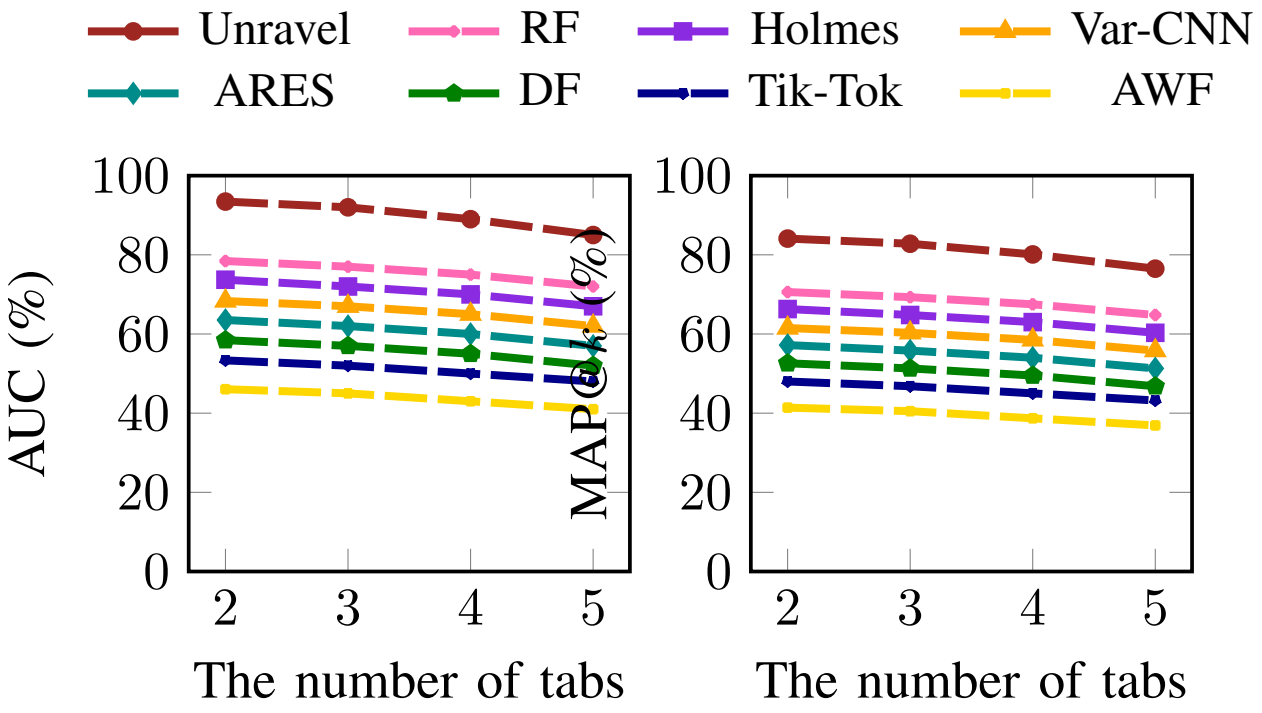
\begin{figure}[tbp]
    \centering
    \begin{tikzpicture}
        \begin{groupplot}[
            group style={
                group size=2 by 1,
                horizontal sep=0.8cm,
            },
            width=4.5cm, height=4.2cm,
            xlabel={The number of tabs},
            xtick={2,3,4,5},
            grid=none,
            axis line style={line width=0.7pt},
            major grid style={line width=0.8pt},
            legend style={
                at={(1.1,1.1)},     
                anchor=south,
                draw=none,
                font=\small,
                legend columns=4,
                column sep=1pt,     
                /tikz/every even column/.append style={column sep=8pt}, 
            },
        ]
        
        \nextgroupplot[ylabel={AUC (\%)}, yticklabel={\pgfmathparse{100*\tick}\pgfmathprintnumber[fixed,precision=0]{\pgfmathresult}}, ymin=0, ymax=1.0]
        \addplot[line width=1.5pt, bfrl, dash pattern=on 8pt off 2pt, mark=*, mark options={fill=bfrl,mark size=1pt,solid} ] coordinates {(2,0.9345)(3,0.92)(4,0.89)(5,0.85)};
        \addlegendentry{Unravel}
        
        \addplot[line width=1.5pt, rf, dash pattern=on 8pt off 2pt, mark=x, mark options={fill=rf,mark size=1pt,solid}] coordinates {(2,0.7843)(3,0.77)(4,0.75)(5,0.72)};
        \addlegendentry{RF}
        
        \addplot[line width=1.5pt, holmes, dash pattern=on 8pt off 2pt, mark=square*, mark options={fill=holmes,mark size=1pt,solid}] coordinates {(2,0.7371)(3,0.72)(4,0.70)(5,0.67)};
        \addlegendentry{Holmes}
        
        \addplot[line width=1.5pt, varcnn, dash pattern=on 8pt off 2pt, mark=triangle*, mark options={fill=varcnn,mark size=1pt,solid}] coordinates {(2,0.6833)(3,0.67)(4,0.65)(5,0.62)};
        \addlegendentry{Var-CNN}
        
        \addplot[line width=1.5pt, ares, dash pattern=on 8pt off 2pt, mark=diamond*, mark options={fill=ares,mark size=1pt,solid}] coordinates {(2,0.6353)(3,0.62)(4,0.60)(5,0.57)};
        \addlegendentry{ARES}
        
        \addplot[line width=1.5pt, df, dash pattern=on 8pt off 2pt, mark=pentagon*, mark options={fill=df,mark size=1pt,solid}] coordinates {(2,0.5844)(3,0.57)(4,0.55)(5,0.52)};
        \addlegendentry{DF}
        
        \addplot[line width=1.5pt, tiktok, dash pattern=on 8pt off 2pt, mark=star, mark options={fill=tiktok,mark size=1pt,solid}] coordinates {(2,0.5333)(3,0.52)(4,0.50)(5,0.48)};
        \addlegendentry{Tik-Tok}
        
        \addplot[line width=1.5pt, awf, dash pattern=on 8pt off 2pt, mark=+, mark options={fill=awf,mark size=1pt,solid}] coordinates {(2,0.4605)(3,0.45)(4,0.43)(5,0.41)};
        \addlegendentry{AWF}
        
        \nextgroupplot[ylabel={MAP@$k$ (\%)}, yticklabel={\pgfmathparse{100*\tick}\pgfmathprintnumber[fixed,precision=0]{\pgfmathresult}}, ymin=0, ymax=1] 
        \addplot[line width=1.5pt, bfrl, dash pattern=on 8pt off 2pt, mark=*, mark options={fill=bfrl,mark size=1pt,solid} ] coordinates {(2,0.841)(3,0.828)(4,0.801)(5,0.765)};  
        \addplot[line width=1.5pt, rf, dash pattern=on 8pt off 2pt, mark=x, mark options={fill=rf,mark size=1pt,solid}] coordinates {(2,0.706)(3,0.693)(4,0.675)(5,0.648)}; 
        \addplot[line width=1.5pt, holmes, dash pattern=on 8pt off 2pt, mark=square*, mark options={fill=holmes,mark size=1pt,solid}] coordinates {(2,0.663)(3,0.648)(4,0.63)(5,0.603)}; 
        \addplot[line width=1.5pt, varcnn, dash pattern=on 8pt off 2pt, mark=triangle*, mark options={fill=varcnn,mark size=1pt,solid}] coordinates {(2,0.615)(3,0.603)(4,0.585)(5,0.558)}; 
        \addplot[line width=1.5pt, ares, dash pattern=on 8pt off 2pt, mark=diamond*, mark options={fill=ares,mark size=1pt,solid}] coordinates {(2,0.572)(3,0.558)(4,0.54)(5,0.513)}; 
        \addplot[line width=1.5pt, df, dash pattern=on 8pt off 2pt, mark=pentagon*, mark options={fill=df,mark size=1pt,solid}] coordinates {(2,0.526)(3,0.513)(4,0.495)(5,0.468)}; 
        \addplot[line width=1.5pt, tiktok, dash pattern=on 8pt off 2pt, mark=star, mark options={fill=tiktok,mark size=1pt,solid}] coordinates {(2,0.48)(3,0.468)(4,0.45)(5,0.432)}; 
        \addplot[line width=1.5pt, awf, dash pattern=on 8pt off 2pt, mark=+, mark options={fill=awf,mark size=1pt,solid}] coordinates {(2,0.414)(3,0.405)(4,0.387)(5,0.369)}; 
        \end{groupplot}
    \end{tikzpicture}
    \caption{AUC and MAP@$k$ as the active tab count increases in the open world.}
    \label{fig:open-wd-multi-tab}
\end{figure}

The multi-tab open-world curves retain a performance lead as tab count increases, although Unravel's AUC falls from 93.45\% to 85.00\% (Figure~\ref{fig:open-wd-multi-tab}).

\takeaway{Unravel identifies monitored websites despite unmonitored traffic, but concurrent page loads remain a source of website fingerprint ambiguity.}

\subsection{RQ2. Module Contributions and Pattern Separation}
\begin{table*}[tb]
    \centering
    \caption{The baselines comparison with the existing methods, where GN denotes the number of groups, AD denotes the intra-group distance, and RD denotes the inter-group distance.}
    \label{tab:baselinesComp}
    \setlength{\tabcolsep}{4mm}
    \begin{tabular}{l|lll|lll|lll|lll}
    \toprule
            & \multicolumn{3}{c|}{\textbf{Raw}}                                  & \multicolumn{3}{c|}{\textbf{Noise Patterns}}                       & \multicolumn{3}{c|}{\textbf{Incomplete Patterns}}                  & \multicolumn{3}{c}{\textbf{Defense Patterns}}                     \\ 
            \cmidrule(lr){2-4}  \cmidrule(lr){5-7}  \cmidrule(lr){8-10}   \cmidrule(lr){11-13}
            & \textbf{GN} & \textbf{AD} & \textbf{RD} & \textbf{GN} & \textbf{AD} & \textbf{RD} & \textbf{GN} & \textbf{AD} & \textbf{RD} & \textbf{GN} & \textbf{AD} & \textbf{RD} \\
      \midrule
    AWF     & 138        & 0.39                 & 1.08                 & 214        & 0.55                 & 0.69                 & 128        & 028                  & 0.72                 & 122        & 0.24                 & 0.65                 \\
    Tik-Tok & 135        & 0.28                 & 1.14                 & 196        & 0.52                 & 0.72                 & 126        & 0.26                 & 0.86                 & 120        & 0.22                 & 0.67                 \\
    DF      & 132        & 0.23                 & 1.12                 & 182        & 0.42                 & 0.75                 & 125        & 0.25                 & 0.84                 & 119        & 0.21                 & 0.69                 \\
    ARES    & 130        & 0.18                 & 1.24                 & 180        & 0.34                 & 0.77                 & 124        & 0.23                 & 0.91                 & 118        & 0.20                 & 0.69                 \\
    Var-CNN & 128        & 0.18                 & 1.26                 & 178        & 0.28                 & 0.79                 & 123        & 0.22                 & 0.92                 & 117        & 0.19                 & 0.71                 \\
    RF      & 126        & 0.17                 & 1.25                 & 166        & 0.28                 & 0.81                 & 122        & 0.21                 & 0.92                 & 116        & 0.18                 & 0.74                 \\
    Holmes  & 124        & 0.16                 & 1.25                 & 165        & 0.27                 & 0.82                 & 122        & 0.20                 & 0.92                 & 115        & 0.17                 & 0.74                 \\
    \textbf{Unravel} & \textbf{124} & \textbf{0.15} & \textbf{1.29}  &\textbf{145} & \textbf{0.26}  & \textbf{0.83}  & \textbf{122} & \textbf{0.21} & \textbf{0.92} & \textbf{115}   & \textbf{0.18} & \textbf{0.74}\\ \bottomrule
    \end{tabular}
\end{table*}
\subsubsection{Module Contributions}
\begin{figure*}[tb]
    \centering
    \begin{tikzpicture}
        \begin{groupplot}[
            group style={
                group size=4 by 1,
                vertical sep=1cm,
                horizontal sep=1.2cm,
            },
            width=4.5cm, height=4.1cm,
            xlabel={The value of $k$},
            xtick={2,3,4,5},
            ymin=0.5, ymax=1.05,
            grid=none,
            axis line style={line width=1.2pt},
            major grid style={line width=0.8pt},
            legend style={
                at={(2.5,1.5)},
                anchor=south,
                draw=none,
                font=\scriptsize,
                legend columns=4,
                column sep=8pt,
            },
        ]
        
        \nextgroupplot[title={(a) 2-tab setting}, ylabel={P@$k$ (\%)}, yticklabel={\pgfmathparse{100*\tick}\pgfmathprintnumber[fixed,precision=0]{\pgfmathresult}}]
        \addplot[line width=1.5pt, pink, dash pattern=on 8pt off 2pt, mark=square, mark options={fill=pink,draw=olive,mark size=1.5pt,solid}] coordinates {(2,0.705)(3,0.688)(4,0.665)(5,0.630)};
        \addlegendentry{w/o traffic disentangler}
        \addplot[line width=1.5pt, magenta, dash pattern=on 8pt off 2pt, mark=triangle*, mark options={fill=magenta,mark size=1pt,solid}] coordinates {(2,0.770)(3,0.748)(4,0.725)(5,0.690)};
        \addlegendentry{w/o pattern evaluator}
        \addplot[line width=1.5pt, violet , dash pattern=on 8pt off 2pt, mark=square*, mark options={fill=red,mark size=1pt,solid}] coordinates {(2,0.955)(3,0.938)(4,0.915)(5,0.880)};
        \addlegendentry{w/o baseline}
        \addplot[line width=1.5pt, bfrl, dash pattern=on 8pt off 2pt, mark=*, mark options={fill=bfrl,mark size=1pt,solid}] coordinates {(2,0.991)(3,0.978)(4,0.958)(5,0.925)};
        \addlegendentry{Unravel}
        
        \nextgroupplot[title={(b) 3-tab setting}, ylabel={P@$k$ (\%)}, yticklabel={\pgfmathparse{100*\tick}\pgfmathprintnumber[fixed,precision=0]{\pgfmathresult}}]
        \addplot[line width=1.5pt, pink, dash pattern=on 8pt off 2pt, mark=square, mark options={fill=pink,draw=olive,mark size=1.5pt,solid}] coordinates {(2,0.685)(3,0.670)(4,0.645)(5,0.615)};
        \addplot[line width=1.5pt, magenta, dash pattern=on 8pt off 2pt, mark=triangle*, mark options={fill=magenta,mark size=1pt,solid}] coordinates {(2,0.745)(3,0.725)(4,0.705)(5,0.670)};
        \addplot[line width=1.5pt, violet , dash pattern=on 8pt off 2pt, mark=square*, mark options={fill=red,mark size=1pt,solid}] coordinates {(2,0.930)(3,0.915)(4,0.890)(5,0.855)};
        \addplot[line width=1.5pt, bfrl, dash pattern=on 8pt off 2pt, mark=*, mark options={fill=bfrl,mark size=1pt,solid}] coordinates {(2,0.965)(3,0.950)(4,0.930)(5,0.900)};
        
        \nextgroupplot[title={(c) 4-tab setting}, ylabel={P@$k$ (\%)}, yticklabel={\pgfmathparse{100*\tick}\pgfmathprintnumber[fixed,precision=0]{\pgfmathresult}}]
        \addplot[line width=1.5pt, pink, dash pattern=on 8pt off 2pt, mark=square, mark options={fill=pink,draw=olive,mark size=1.5pt,solid}] coordinates {(2,0.660)(3,0.645)(4,0.620)(5,0.595)};
        \addplot[line width=1.5pt, magenta, dash pattern=on 8pt off 2pt, mark=triangle*, mark options={fill=magenta,mark size=1pt,solid}] coordinates {(2,0.720)(3,0.700)(4,0.675)(5,0.645)};
        \addplot[line width=1.5pt, violet , dash pattern=on 8pt off 2pt, mark=square*, mark options={fill=red,mark size=1pt,solid}] coordinates {(2,0.900)(3,0.880)(4,0.855)(5,0.820)};
        \addplot[line width=1.5pt, bfrl, dash pattern=on 8pt off 2pt, mark=*, mark options={fill=bfrl,mark size=1pt,solid}] coordinates {(2,0.935)(3,0.915)(4,0.890)(5,0.855)};
        
        \nextgroupplot[title={(d) 5-tab setting}, ylabel={P@$k$ (\%)}, yticklabel={\pgfmathparse{100*\tick}\pgfmathprintnumber[fixed,precision=0]{\pgfmathresult}}]
        \addplot[line width=1.5pt, pink, dash pattern=on 8pt off 2pt, mark=square, mark options={fill=pink,draw=olive,mark size=1.5pt,solid}] coordinates {(2,0.630)(3,0.615)(4,0.590)(5,0.560)};
        \addplot[line width=1.5pt, magenta, dash pattern=on 8pt off 2pt, mark=triangle*, mark options={fill=magenta,mark size=1pt,solid}] coordinates {(2,0.695)(3,0.675)(4,0.650)(5,0.620)};
        \addplot[line width=1.5pt, violet , dash pattern=on 8pt off 2pt, mark=square*, mark options={fill=red,mark size=1pt,solid}] coordinates {(2,0.865)(3,0.845)(4,0.820)(5,0.785)};
        \addplot[line width=1.5pt, bfrl, dash pattern=on 8pt off 2pt, mark=*, mark options={fill=bfrl,mark size=1pt,solid}] coordinates {(2,0.905)(3,0.885)(4,0.860)(5,0.825)};
        
        \end{groupplot}
    \end{tikzpicture}
    \caption{Ablation study of Unravel under different multi-tab settings and $k$ values in multi-label classification, where P@$k$ is the precision at top $k$.}
    \label{fig:ablation-bfrl-perturbed}
\end{figure*}
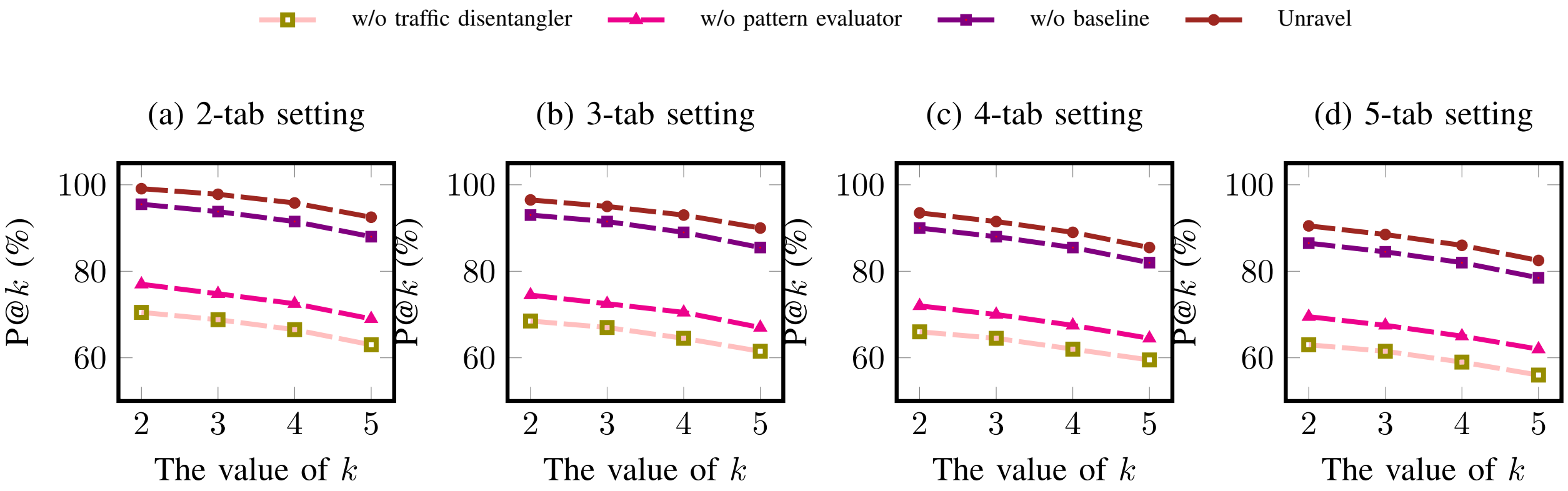

We compare three variants, retaining the remaining experimental steps:
\begin{itemize}
    \item Without the traffic disentangler: replace learned burst assignment with clustering.
    \item Without the pattern evaluator: remove the evaluator module.
    \item Without baseline construction: replace baseline construction with clustering.
\end{itemize}
Figure~\ref{fig:ablation-bfrl-perturbed} reports P@$k$ for two to five tabs. In the two-tab, $k=2$ setting, the full model scores 99.10\%, compared with 70.50\% without the disentangler, 77.00\% without the evaluator, and 95.50\% without baseline construction. The plotted coordinates therefore show differences of 28.60, 22.10, and 3.60 points in this setting. The same ordering holds in the other plotted settings.

The ablations distinguish errors introduced during reconstruction from those introduced when reconstructed patterns are grouped for identification. Removing the disentangler changes fragment attribution, while removing the evaluator eliminates the feedback used to assess assignments. Replacing baseline construction affects the later consolidation of patterns. The larger degradation in the first two variants suggests that preserving website evidence during assembly is more consequential than regrouping patterns after attribution errors have already occurred.

\subsubsection{Pattern Separation}
Figure~\ref{fig:consistency} visualizes the constructed patterns, and Table~\ref{tab:baselinesComp} reports group counts, intra-group distances, and inter-group distances. The baseline representations come from their classifiers; Unravel uses patterns from its traffic disentangler. On raw traffic, Unravel has an intra-group distance of 0.15 and inter-group distance of 1.29, compared with 0.16 and 1.25 for Holmes. Under noise, the corresponding values are 0.26 and 0.83 versus 0.27 and 0.82. Unravel does not improve every distance: Holmes has a smaller intra-group distance on incomplete and defended patterns, and several methods tie on inter-group distance.
\input{figures/10_website_patterns}

For Unravel, noise increases the intra-group distance from 0.15 to 0.26 while reducing the inter-group distance from 1.29 to 0.83. Perturbations therefore affect both forms of separation relevant to WF. Visits to the same website become less consistent, and patterns from different websites become harder to distinguish. The group-distance analysis complements the ablations by showing the representation changes that accompany identification errors.

Group counts reveal another effect of perturbations. Unravel produces 124 groups on raw traffic and 145 on noisy traffic, compared with 124 and 165 for Holmes. Noise therefore adds 21 groups for Unravel and 41 for Holmes. Alongside the distance measurements, the smaller increase suggests that Unravel limits the fragmentation of recurring website patterns under noise. Group counts describe the maintained representations, which can include several variants of one website.

\takeaway{For multi-tab WF, deciding which bursts belong together contributes more to identification than grouping reconstructed website patterns afterward.}

\subsection{RQ3. Robustness to Traffic Perturbations}
\begin{table*}[tb]
    \centering
    \caption{Experimental results for Unravel and comparison models in flawed datasets. All metrics are reported in percent.}
    \label{tab:total_flawed}
    \begin{tabular}{c|cccc|cccc|cccc}
        \toprule
            \multirow{2}{*}{Model} & \multicolumn{4}{c|}{Noise Dataset} & \multicolumn{4}{c|}{Incomplete Traffic Dataset} & \multicolumn{4}{c}{Defense Dataset} \\ \cmidrule(lr){2-5}  \cmidrule(lr){6-9}  \cmidrule(lr){10-13}
                                & Precision    & Recall    & F1-score     & AUC    & Precision        & Recall       & F1-score        & AUC       & Precision    & Recall    & F1-score     & AUC    \\
        \midrule
            AWF                    & 62.16 & 62.44 & 62.25 & 62.22 & 40.33     & 40.33    & 40.32    & 40.32    & 44.04 & 44.01 & 44.01 & 44.01 \\
            Tik-Tok                & 68.27 & 68.29 & 68.29 & 68.24 & 44.95     & 44.95    & 44.95    & 44.96    & 47.68 & 47.65 & 47.65 & 47.65 \\
            DF                     & 69.97 & 70.01 & 69.98 & 69.98 & 49.19     & 49.20    & 49.21    & 49.20    & 56.78 & 56.65 & 56.65 & 56.64 \\
            ARES                   & 75.18 & 75.31 & 75.28 & 75.31 & 50.66     & 50.65    & 50.66    & 50.65    & 63.97 & 63.96 & 63.95 & 63.96 \\
            Var-CNN                & 78.08 & 77.98 & 78.01 & 78.01 & 66.46     & 66.41    & 66.45    & 66.43    & 68.57 & 68.58 & 68.57 & 68.57 \\
            RF                     & 78.19 & 78.18 & 78.18 & 78.18 & 68.75     & 68.75    & 68.74    & 68.75    & 71.09 & 71.11 & 71.10 & 71.11 \\
            Holmes                 & 81.13 & 81.22 & 81.22 & 81.21 & 78.38     & 78.38    & 78.38    & 78.39    & 85.59 & 85.60 & 85.61 & 85.60 \\
            \textbf{Unravel}  & \textbf{94.39} & \textbf{94.41} & \textbf{94.41} & \textbf{94.41} & \textbf{98.33} & \textbf{98.36} & \textbf{98.35} & \textbf{98.36} & \textbf{95.98} & \textbf{96.02} & \textbf{96.01} & \textbf{96.02} \\
        \bottomrule
    \end{tabular}
\end{table*}

\paragraph{Transformed public traces} Table~\ref{tab:total_flawed} reports results after delay injection, packet removal, and defense transformations. Compared with Holmes, Unravel's F1-score differences are 13.19 points for noisy traces, 19.97 points for incomplete traces, and 10.40 points for defended traces. The corresponding AUC differences are 13.20, 19.97, and 10.42 points. Appendix~\ref{app:flawed} separates perturbation levels and defense types; Appendix~\ref{app:dataset} retains the construction settings.

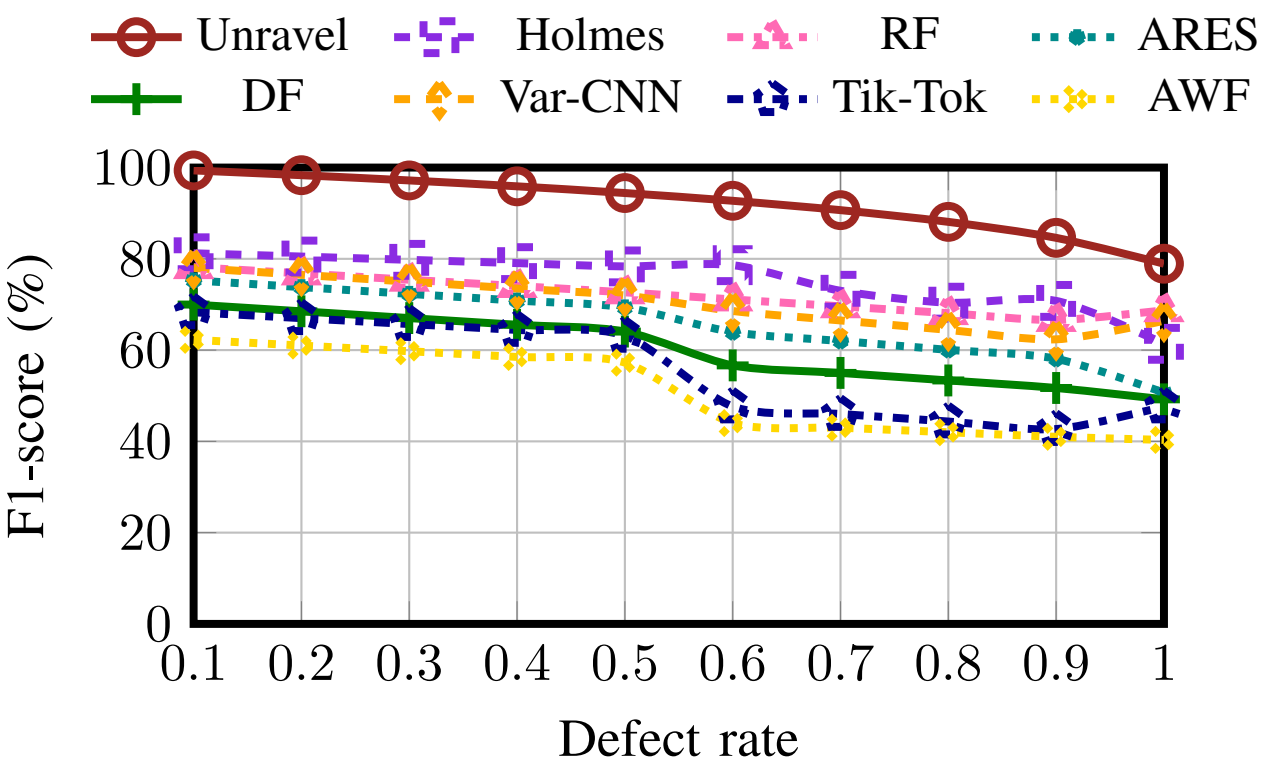
\begin{figure}[tbp]
    \centering
    \begin{tikzpicture}
    \begin{axis}[
        width=8cm,
        height=4.6cm,
        xlabel={Defect rate},
        ylabel={F1-score (\%)},
        xmin=0.1, xmax=1.0,
        ymin=0, ymax=100,
        xtick={0.1,0.2,...,1.0},
        ytick={0,20,40,60,80,100},
        grid=major,
        legend style={
            at={(0.5,1.05)},
            anchor=south,
            legend columns=4,
            /tikz/every even column/.append style={column sep=0.2cm},
            draw=none,
            font=\small,
        },
        line width=1.5pt,
        mark size=3pt,
        every axis plot/.append style={smooth},
    ]

    \addplot[color=bfrl, mark=o, solid] coordinates {
    (0.1, 99.37) (0.2, 98.33) (0.3, 97.18) (0.4, 95.89) (0.5, 94.42) (0.6, 92.72) (0.7, 90.67) (0.8, 88.10) (0.9, 84.60) (1.0, 78.93)
    };
    \addlegendentry{Unravel}

    \addplot[color=holmes, mark=square, dashed] coordinates {
    (0.1, 81.22) (0.2, 80.50) (0.3, 79.78) (0.4, 79.06) (0.5, 78.34) (0.6, 78.61) (0.7, 73.00) (0.8, 70.39) (0.9, 70.78) (1.0, 61.38)
    };
    \addlegendentry{Holmes}

    \addplot[color=rf, mark=triangle, dashdotted] coordinates {
    (0.1, 78.18) (0.2, 76.80) (0.3, 75.42) (0.4, 74.04) (0.5, 72.66) (0.6, 71.10) (0.7, 69.60) (0.8, 68.10) (0.9, 66.60) (1.0, 68.74)
    };
    \addlegendentry{RF}

    \addplot[color=ares, mark=star, dotted] coordinates {
    (0.1, 75.28) (0.2, 73.80) (0.3, 72.32) (0.4, 70.84) (0.5, 69.36) (0.6, 63.95) (0.7, 62.00) (0.8, 60.05) (0.9, 58.10) (1.0, 50.66)
    };
    \addlegendentry{ARES}

    \addplot[color=df, mark=+, solid] coordinates {
    (0.1, 69.98) (0.2, 68.50) (0.3, 67.02) (0.4, 65.54) (0.5, 64.06) (0.6, 56.65) (0.7, 55.00) (0.8, 53.35) (0.9, 51.70) (1.0, 49.21)
    };
    \addlegendentry{DF}

    \addplot[color=varcnn, mark=diamond, dashed] coordinates {
    (0.1, 78.01) (0.2, 76.50) (0.3, 74.99) (0.4, 73.48) (0.5, 71.97) (0.6, 68.57) (0.7, 66.50) (0.8, 64.43) (0.9, 62.36) (1.0, 66.43)
    };
    \addlegendentry{Var-CNN}

    \addplot[color=tiktok, mark=pentagon, dashdotted] coordinates {
    (0.1, 68.29) (0.2, 67.00) (0.3, 65.71) (0.4, 64.42) (0.5, 63.13) (0.6, 47.65) (0.7, 46.00) (0.8, 44.35) (0.9, 42.70) (1.0, 47.65)
    };
    \addlegendentry{Tik-Tok}

    \addplot[color=awf, mark=x, dotted] coordinates {
    (0.1, 62.25) (0.2, 61.00) (0.3, 59.75) (0.4, 58.50) (0.5, 57.25) (0.6, 44.01) (0.7, 43.00) (0.8, 42.00) (0.9, 41.00) (1.0, 40.32)
    };
    \addlegendentry{AWF}

    \end{axis}
    \end{tikzpicture}
    \caption{Online defective detection performance of various models across different defect rates. Lower defect rate indicates a better (less defective) scenario.}
    \label{fig:online_defective_detection}
\end{figure}

\paragraph{Transformed collected traces} The online replay curves vary the defect rate (Figures~\ref{fig:online_defective_detection} and~\ref{fig:online_defective_detection_auc}). At rate 0.8, the plotted F1-score is 88.10\%, while AUC is 98.95\%. Across rates 0.1 to 1.0, F1 decreases from 99.37\% to 78.93\%. A high AUC at a particular defect rate therefore does not imply equally high F1 at the chosen decision rule.

Delays alter temporal relationships, capture loss reduces the packet sequence, and defenses modify volume or scheduling. The aggregate defect rate combines different losses of WF evidence. At high defect rates, website ranking remains strong even as visit-level F1 declines.

The perturbation-specific experiments in Appendix~\ref{app:flawed} separate sensitivity to timing from sensitivity to packet coverage. Across capture-loss probabilities of 0.2, 0.4, and 0.6, Unravel's F1 remains between 97.62\% and 98.78\%. Across the tested delay ratios, F1 decreases from 99.07\% to 85.04\%. The contrasting trends indicate that retaining fewer packets and perturbing their temporal relationships pose different difficulties for WF. Partial traffic can preserve recognizable local sequences even when individual observations are missing.
\begin{figure}[tbp]
    \centering
    \begin{tikzpicture}
    \begin{axis}[
        width=8cm,
        height=4.6cm,
        xlabel={Defect rate},
        ylabel={AUC (\%)},
        xmin=0.1, xmax=1.0,
        ymin=0, ymax=100,
        xtick={0.1,0.2,...,1.0},
        ytick={0,20,40,60,80,100},
        grid=major,
        line width=1.5pt,
        mark size=3pt,
        every axis plot/.append style={smooth},
        legend style={
            at={(0.5,1.05)},
            anchor=south,
            legend columns=4,
            draw=none,
            font=\small,
        },
    ]

    \addplot[color=bfrl, mark=o, solid] coordinates {
    (0.1, 99.94) (0.2, 98.97) (0.3, 99.98) (0.4, 99.70) (0.5, 99.63) (0.6, 98.12) (0.7, 98.77) (0.8, 98.95) (0.9, 90.38) (1.0, 90.38)
    };
    \addlegendentry{Unravel}

    \addplot[color=holmes, mark=square, dashed] coordinates {
    (0.1, 81.21) (0.2, 80.50) (0.3, 79.79) (0.4, 79.08) (0.5, 78.37) (0.6, 75.60) (0.7, 73.00) (0.8, 70.40) (0.9, 67.80) (1.0, 68.39)
    };
    \addlegendentry{Holmes}

    \addplot[color=rf, mark=triangle, dashdotted] coordinates {
    (0.1, 78.18) (0.2, 76.80) (0.3, 75.42) (0.4, 74.04) (0.5, 72.66) (0.6, 71.10) (0.7, 69.60) (0.8, 68.10) (0.9, 66.60) (1.0, 68.74)
    };
    \addlegendentry{RF}

    \addplot[color=ares, mark=star, dotted] coordinates {
    (0.1, 75.28) (0.2, 73.80) (0.3, 72.32) (0.4, 70.84) (0.5, 69.36) (0.6, 63.95) (0.7, 62.00) (0.8, 60.05) (0.9, 58.10) (1.0, 50.66)
    };
    \addlegendentry{ARES}

    \addplot[color=df, mark=+, solid] coordinates {
        (0.1, 78.00) (0.2, 77.00) (0.3, 75.00) (0.4, 72.00) (0.5, 68.00) (0.6, 60.46) (0.7, 58.00) (0.8, 45.00) (0.9, 30.00) (1.0, 20.00)
    };
    \addlegendentry{DF}

    \addplot[color=varcnn, mark=diamond, dashed] coordinates {
        (0.1, 76.00) (0.2, 75.00) (0.3, 73.00) (0.4, 70.00) (0.5, 65.00) (0.6, 55.00) (0.7, 52.63) (0.8, 40.00) (0.9, 25.00) (1.0, 15.00)
    };
    \addlegendentry{Var-CNN}

    \addplot[color=tiktok, mark=pentagon, dashdotted] coordinates {
        (0.1, 68.00) (0.2, 67.00) (0.3, 65.00) (0.4, 62.00) (0.5, 58.00) (0.6, 48.00) (0.7, 35.00) (0.8, 33.97) (0.9, 20.00) (1.0, 10.00)
    };
    \addlegendentry{Tik-Tok}

    \addplot[color=awf, mark=x, dotted] coordinates {
        (0.1, 5.00) (0.2, 15.00) (0.3, 25.00) (0.4, 35.00) (0.5, 45.00) (0.6, 50.00) (0.7, 52.00) (0.8, 53.00) (0.9, 54.00) (1.0, 25.63)
    };
    \addlegendentry{AWF}

    \end{axis}
    \end{tikzpicture}
    \caption{Online defective detection AUC performance of various models across different defect rates. Lower defect rate indicates a better (less defective) scenario.}
    \label{fig:online_defective_detection_auc}
\end{figure}

\takeaway{Under traffic perturbations, WF models can still rank monitored websites highly while making incorrect decisions about which websites were visited.}

\subsection{RQ4. Computational Cost}
\begin{table*}[]
    \centering
    \caption{Reported inference time and memory across different numbers of active tabs. Unravel achieves the lowest overhead in both dimensions.}
    \label{tab:performComp}
    \setlength{\tabcolsep}{4mm}
    \begin{tabular}{c c *{8}{c}}
    \toprule
    \multirow{2}{*}{Tab} & \multicolumn{1}{c}{\multirow{2}{*}{Overhead}} & \multicolumn{8}{c}{Model} \\
    \cmidrule(l){3-10}
     & & AWF & Tik-Tok & DF & ARES & Var-CNN & RF & Holmes & \textbf{Unravel} \\
    \midrule
    \multirow{2}{*}{2} 
        & Time (s)   & 823.4 & 287.1 & 618.7 & 1247.8 & 732.5 & 508.9 & 915.3 & \textbf{48.2} \\
        & Memory (MB)& 1247.2& 508.3 & 915.6 & 1836.4 & 1029.8& 763.2 & 1328.7& \textbf{287.0} \\
    \midrule
    \multirow{2}{*}{3} 
        & Time (s)   & 825.1 & 288.3 & 620.4 & 1260.5 & 735.2 & 511.6 & 918.0 & \textbf{48.5} \\
        & Memory (MB)& 1260.5& 515.7 & 925.3 & 1852.8 & 1042.1& 772.9 & 1342.5& \textbf{289.4} \\
    \midrule
    \multirow{2}{*}{4} 
        & Time (s)   & 836.9 & 289.9 & 622.1 & 1273.2 & 738.0 & 514.3 & 920.7 & \textbf{48.8} \\
        & Memory (MB)& 1273.2& 522.1 & 934.0 & 1869.1 & 1054.3& 782.5 & 1356.3& \textbf{291.8} \\
    \midrule
    \multirow{2}{*}{5} 
        & Time (s)   & 828.6 & 291.2 & 623.8 & 1285.9 & 740.7 & 517.0 & 923.4 & \textbf{49.1} \\
        & Memory (MB)& 1285.9& 529.4 & 943.6 & 1885.5 & 1066.6& 792.2 & 1370.1& \textbf{294.2} \\
    \bottomrule
    \end{tabular}
\end{table*}

Table~\ref{tab:performComp} reports inference time and memory across two to five tabs. Unravel's reported time increases from 48.2 to 49.1 seconds, and memory from 287.0 to 294.2 MB.

Across the tested range, the time increase is approximately 1.9\% and the memory increase approximately 2.5\%. Additional tab activity causes modest changes in aggregate processing cost over the tested range. For deployment, candidate-sequence capacity and the number of monitored references are separate cost factors. More candidate sequences enlarge the reconstruction problem, while additional references increase the comparisons used for website labeling.

Tik-Tok has the lowest inference time among the comparison methods, requiring 287.1 seconds at two tabs and 291.2 seconds at five tabs. Both measurements are approximately six times Unravel's processing time for the corresponding setting. At five tabs, Tik-Tok also uses 529.4 MB, compared with Unravel's 294.2 MB. The efficiency advantage thus persists across the evaluated concurrency range in both processing time and memory consumption.

The training comparison uses 20 epochs and batches of 128 samples. At two tabs, the reported times are 4174.72 seconds for Unravel, 512439.54 for Holmes, 891643.85 for ARES, and 818647.53 for RF (Figure~\ref{fig:performance_and_loss}(a)). Their time ratios to Unravel are approximately 123, 214, and 196.  The loss curves show evaluator loss decreasing substantially by about epoch 10 and actor loss leveling near epochs 13--14 (Figure~\ref{fig:performance_and_loss}(b)).
\begin{figure}[htbp]
\centering
\subfloat[Training time for different models with varying numbers of tabs. The Y-axis uses a logarithmic scale.\label{fig:performance}]{%
\begin{tikzpicture}
\begin{axis}[
        ybar,
        ylabel={Training Time (s)},
        xlabel={The number of tabs},
        symbolic x coords={2, 3, 4, 5},
        xtick=data,
        enlarge x limits=0.05,
        ymin=1000,
        ymode=log,
        log basis y=10,
        ymajorgrids=false,
        grid style={dashed, gray!30},
        axis lines*=box,
        tick align=inside, 
        axis line style={thick},
        tick label style={font=\tiny},
        label style={font=\tiny},
        ylabel style={yshift=-6pt},
        xlabel style={yshift=6pt},
        legend style={
            at={(0.5,1.02)},
            anchor=south,
            legend columns=4,
            draw=none,
            font=\tiny,
        },
        legend image code/.code={
            \draw[#1, fill=#1] (0cm,-0.02cm) rectangle (0.1cm,0.1cm);
        },
        width=0.48\columnwidth,
        height=4.8cm,
        bar width=0.7pt,
    ]
    \addplot[color=varcnn, fill=varcnn!70] coordinates {(2, 34162.60) (3, 76865.85) (4, 136650.40) (5, 213516.25)};
    \addlegendentry{Var-CNN}
    
    \addplot[color=tiktok, fill=tiktok!70] coordinates {(2, 5197.52) (3, 11694.42) (4, 20790.08) (5, 32484.50)};
    \addlegendentry{Tik-Tok}
    
    \addplot[color=df, fill=df!70] coordinates {(2, 48510.89) (3, 109149.50) (4, 194043.56) (5, 303193.06)};
    \addlegendentry{DF}
    
    \addplot[color=awf, fill=awf!70] coordinates {(2, 6312.38) (3, 14202.85) (4, 25249.52) (5, 39452.38)};
    \addlegendentry{AWF}
    
    \addplot[color=holmes, fill=holmes!70] coordinates {(2, 512439.54) (3, 1152988.96) (4, 2049758.16) (5, 3202747.12)};
    \addlegendentry{Holmes}
    
    \addplot[color=ares, fill=ares!70] coordinates {(2, 891643.85) (3, 2006198.66) (4, 3566575.40) (5, 5572774.06)};
    \addlegendentry{ARES}
    
    \addplot[color=rf, fill=rf!70] coordinates {(2, 818647.53) (3, 1841956.94) (4, 3274590.12) (5, 5116547.06)};
    \addlegendentry{RF}
    
    \addplot[color=bfrl, fill=bfrl!70] coordinates {(2, 4174.72) (3, 9393.12) (4, 16698.88) (5, 26092.00)};
    \addlegendentry{Unravel}
\end{axis}
\end{tikzpicture}%
}
\hfill
\subfloat[Actor and evaluator loss during training.\label{fig:loss_curves}]{%
\begin{tikzpicture}
\begin{axis}[
    xlabel={Epoch},
    ylabel={Actor Loss},
    ylabel style={yshift=-6pt},
    xlabel style={yshift=6pt},
    ymin=-17, ymax=1,
    xmin=0, xmax=15,
    grid=none,
    grid style={dashed, gray!30},
    axis line style={thick},
    legend style={
        at={(0.5,1.15)},
        anchor=south,
        draw=none,
        font=\tiny,
    },
    axis lines*=left,
    tick label style={font=\tiny},
    label style={font=\tiny},
    width=0.48\columnwidth,
    height=4.8cm,
]
\addplot[color=red, mark=*, thick, smooth, mark size=1pt] coordinates {
    (1, 0) (2, -1) (3, -4) (4, -6) (5, -7) (6, -8) (7, -7) (8, -8) (9, -9) (10, -11) (11, -13) (12, -15) (13, -16) (14, -16)
};
\addlegendentry{Actor loss}
\end{axis}
\begin{axis}[
    axis lines*=right,
    ylabel={Pattern Evaluator Loss},
    ylabel style={yshift=6pt},
    xlabel style={yshift=6pt},
    ymin=1000, ymax=4000,
    xmin=0, xmax=15,
    xticklabels={},
    ytick={0,1000,2000,3000,4000},
    grid=none,
    grid style={dashed, gray!30},
    axis line style={thick},
    legend style={
        at={(0.5,1)},
        anchor=south,
        draw=none,
        font=\tiny,
    },
    tick label style={font=\tiny},
    label style={font=\tiny},
    width=0.48\columnwidth,
    height=4.8cm,
]
\addplot[color=blue, mark=square*, thick, smooth, mark size=1pt] coordinates {
    (1, 3500) (2, 2500) (3, 1800) (4, 1500) (5, 2500) (6, 1000) (7, 500) (8, 600) (9, 100) (10, 50) (11, 30) (12, 20) (13, 10) (14, 10)
};
\addlegendentry{Pattern Evaluator loss}
\end{axis}
\end{tikzpicture}%
}

\caption{Training time and optimization losses.}
\label{fig:performance_and_loss}
\end{figure}

\takeaway{Across the tested tab counts, Unravel identifies concurrent website visits with little increase in aggregate inference time or memory.}

\subsection{RQ5. Early Detection}
We replay the collected browsing traffic using TCPDUMP~\cite{tcpdump}. At a traffic loading ratio of 0.4, the plotted F1 and AUC curves both report 92.96\%, compared with 65.71\% for Holmes, a difference of 27.25 points at that loading ratio (Figures~\ref{fig:online_real_detection_f1} and~\ref{fig:online_real_detection_auc}). At full loading, Unravel reaches 99.21\% and Holmes 93.70\% on both curves. Early performance is lower: Unravel's F1 is 38.59\% at ratio 0.1 and 46.55\% at ratio 0.2. The curves show an initial low-accuracy period followed by more accurate identification as traffic accumulates.

Short prefixes can contain patterns shared by several websites, so full-trace accuracy does not characterize early detection. The loading-ratio curves reveal how additional observations resolve website ambiguity. Because websites transmit at different rates, traffic fractions describe the evidence available for WF.

\begin{figure}[htbp]
    \centering
    \begin{tikzpicture}
    \begin{axis}[
        width=8cm,
        height=4.6cm,
        xlabel={Traffic loading ratio},
        ylabel={F1-score (\%)},
        xmin=0.1, xmax=1.0,
        ymin=0, ymax=100,
        xtick={0.1,0.2,...,1.0},
        ytick={0,20,40,60,80,100},
        grid=major,
        legend style={
            at={(0.5,1.05)},
            anchor=south,
            legend columns=4,
            /tikz/every even column/.append style={column sep=0.2cm},
            draw=none,
            font=\small,
        },
        line width=1.5pt,
        mark size=3pt,
        every axis plot/.append style={smooth},
    ]

    \addplot[color=bfrl, mark=o, solid] coordinates {
    (0.1, 38.59)
    (0.2, 46.55)
    (0.3, 70.19)
    (0.4, 92.96)
    (0.5, 94.00)
    (0.6, 95.04)
    (0.7, 96.09)
    (0.8, 97.12)
    (0.9, 98.18)
    (1.0, 99.21)
    };
    \addlegendentry{Unravel}

    \addplot[color=holmes, mark=square, dashed] coordinates {
     (0.1, 38.16)
    (0.2, 41.41)
    (0.3, 48.59)
    (0.4, 65.71)
    (0.5, 77.73)
    (0.6, 83.16)
    (0.7, 86.64)
    (0.8, 88.92)
    (0.9, 91.94)
    (1.0, 93.70)
    };
    \addlegendentry{Holmes}

    \addplot[color=rf, mark=triangle, dashdotted] coordinates {
        (0.1, 25.00) (0.2, 35.00) (0.3, 50.00) (0.4, 65.00) (0.5, 75.00) (0.6, 80.00) (0.7, 83.00) (0.8, 85.00) (0.9, 86.00) (1.0, 81.03)
    };
    \addlegendentry{RF}

    \addplot[color=ares, mark=star, dotted] coordinates {
       (0.1, 22.00) (0.2, 32.00) (0.3, 47.00) (0.4, 60.00) (0.5, 70.00) (0.6, 75.00) (0.7, 78.00) (0.8, 80.00) (0.9, 81.00) (1.0, 79.24)
    };
    \addlegendentry{ARES}

    \addplot[color=df, mark=+, solid] coordinates {
    (0.1, 49.21) (0.2, 51.70) (0.3, 53.35) (0.4, 55.00) (0.5, 56.65) (0.6, 64.06) (0.7, 65.54) (0.8, 67.02) (0.9, 68.50) (1.0, 69.98)
    };
    \addlegendentry{DF}

    \addplot[color=varcnn, mark=diamond, dashed] coordinates {
    (0.1, 62.36) (0.2, 64.43) (0.3, 66.43) (0.4, 66.50) (0.5, 68.57) (0.6, 71.97) (0.7, 73.48) (0.8, 74.99) (0.9, 76.50) (1.0, 78.01)
    };
    \addlegendentry{Var-CNN}

    \addplot[color=tiktok, mark=pentagon, dashdotted] coordinates {
    (0.1, 42.70) (0.2, 44.35) (0.3, 46.00) (0.4, 47.65) (0.5, 47.65) (0.6, 63.13) (0.7, 64.42) (0.8, 65.71) (0.9, 67.00) (1.0, 68.29)
    };
    \addlegendentry{Tik-Tok}

    \addplot[color=awf, mark=x, dotted] coordinates {
    (0.1, 40.32) (0.2, 41.00) (0.3, 42.00) (0.4, 43.00) (0.5, 44.01) (0.6, 57.25) (0.7, 58.50) (0.8, 59.75) (0.9, 61.00) (1.0, 62.25)
    };
    \addlegendentry{AWF}

    \end{axis}
    \end{tikzpicture}
    \caption{The F1-score of automated browsing replay.}
    \label{fig:online_real_detection_f1}
\end{figure}
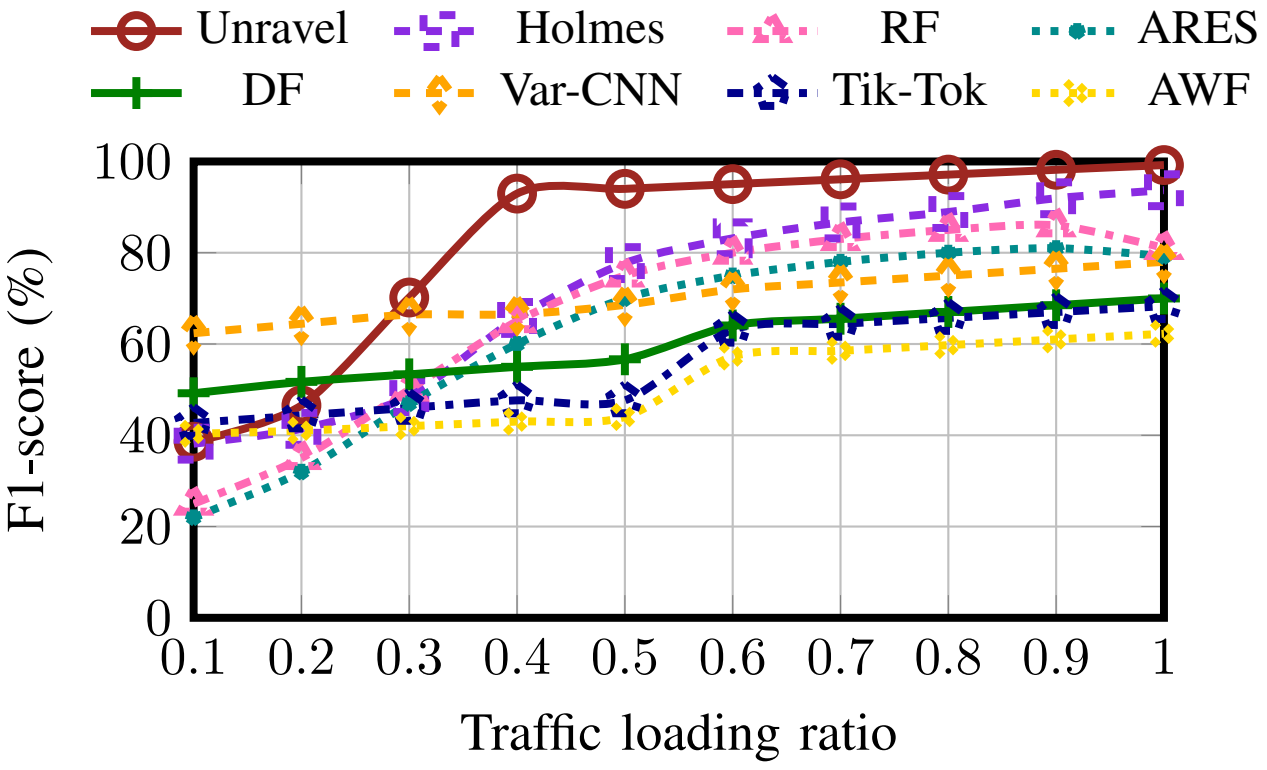
\begin{figure}[htbp]
    \centering
    \begin{tikzpicture}
    \begin{axis}[
        width=8cm,
        height=4.6cm,
        xlabel={Traffic loading ratio},
        ylabel={AUC (\%)},
        xmin=0.1, xmax=1.0,
        ymin=0, ymax=100,
        xtick={0.1,0.2,...,1.0},
        ytick={0,20,40,60,80,100},
        grid=major,
        legend style={
            at={(0.5,1.05)},
            anchor=south,
            legend columns=4,
            /tikz/every even column/.append style={column sep=0.2cm},
            draw=none,
            font=\small,
        },
        line width=1.5pt,
        mark size=3pt,
        every axis plot/.append style={smooth},
    ]

    \addplot[color=bfrl, mark=o, solid] coordinates {
        (0.1, 38.66) (0.2, 46.58) (0.3, 70.18) (0.4, 92.96) (0.5, 94.00) (0.6, 95.04) (0.7, 96.09) (0.8, 97.12) (0.9, 98.17) (1.0, 99.21)
    };
    \addlegendentry{Unravel}

    \addplot[color=holmes, mark=square, dashed] coordinates {
        (0.1, 38.18) (0.2, 41.41) (0.3, 48.53) (0.4, 65.71) (0.5, 77.75) (0.6, 83.16) (0.7, 86.62) (0.8, 88.90) (0.9, 91.94) (1.0, 93.70)
    };
    \addlegendentry{Holmes}

    \addplot[color=rf, mark=triangle, dashdotted] coordinates {
        (0.1, 25.00) (0.2, 35.00) (0.3, 50.00) (0.4, 65.00) (0.5, 75.00) (0.6, 80.00) (0.7, 83.00) (0.8, 85.00) (0.9, 86.00) (1.0, 81.03)
    };
    \addlegendentry{RF}

    \addplot[color=ares, mark=star, dotted] coordinates {
        (0.1, 22.00) (0.2, 32.00) (0.3, 47.00) (0.4, 60.00) (0.5, 70.00) (0.6, 75.00) (0.7, 78.00) (0.8, 80.00) (0.9, 81.00) (1.0, 79.24)
    };
    \addlegendentry{ARES}

    \addplot[color=df, mark=+, solid] coordinates {
        (0.1, 20.00) (0.2, 30.00) (0.3, 45.00) (0.4, 58.00) (0.5, 68.00) (0.6, 72.00) (0.7, 75.00) (0.8, 77.00) (0.9, 78.00) (1.0, 80.46)
    };
    \addlegendentry{DF}

    \addplot[color=varcnn, mark=diamond, dashed] coordinates {
        (0.1, 15.00) (0.2, 25.00) (0.3, 40.00) (0.4, 55.00) (0.5, 65.00) (0.6, 70.00) (0.7, 73.00) (0.8, 75.00) (0.9, 76.00) (1.0, 72.63)
    };
    \addlegendentry{Var-CNN}

    \addplot[color=tiktok, mark=pentagon, dashdotted] coordinates {
        (0.1, 10.00) (0.2, 20.00) (0.3, 35.00) (0.4, 48.00) (0.5, 58.00) (0.6, 62.00) (0.7, 65.00) (0.8, 67.00) (0.9, 68.00) (1.0, 63.97)
    };
    \addlegendentry{Tik-Tok}

    \addplot[color=awf, mark=x, dotted] coordinates {
        (0.1, 5.00) (0.2, 15.00) (0.3, 25.00) (0.4, 35.00) (0.5, 45.00) (0.6, 50.00) (0.7, 52.00) (0.8, 53.00) (0.9, 54.00) (1.0, 55.63)
    };
    \addlegendentry{AWF}

    \end{axis}
    \end{tikzpicture}
    \caption{The AUC of automated browsing replay.}
    \label{fig:online_real_detection_auc}
\end{figure}
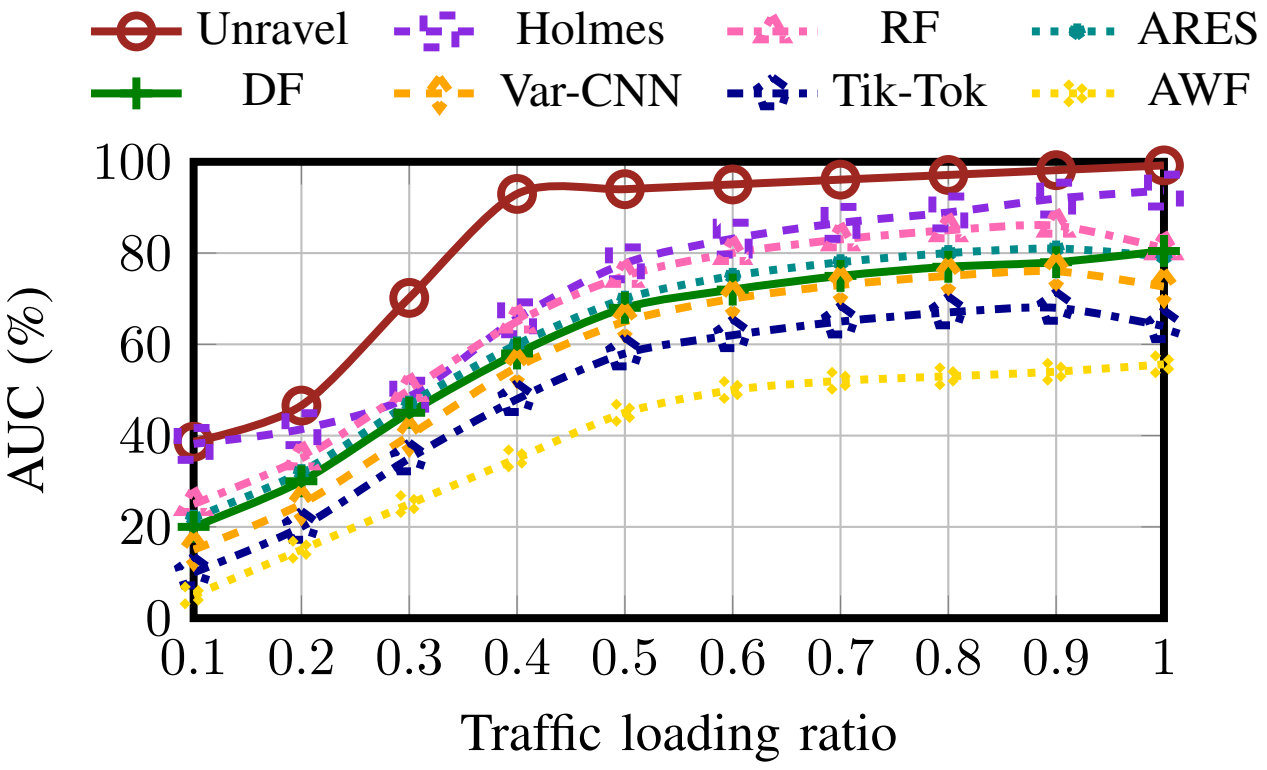

Unravel's F1 advantage over Holmes narrows from 27.25 points at 40\% loading to 5.51 points at full loading, showing a greater benefit before complete website fingerprints are available.

\takeaway{Early WF requires sufficient website-specific evidence, making the traffic needed for a reliable decision as important as final identification accuracy.}
\FloatBarrier

\section{Limitations and Defensive Implications}
\paragraph{Rapidly changing traffic} Online updates depend on recurring local patterns. When website visits and traffic patterns change faster than the model can accumulate consistent observations, policy and baseline updates may be unstable. Buffering similar patterns before batch updates is a possible mitigation, but would add latency and remains unevaluated.

\paragraph{Sparse visits and cold starts} Rare target visits may provide insufficient evidence for stable website baselines, and frequency filtering can suppress infrequent patterns. Direct reference matching could reduce dependence on recurring visits but may increase sensitivity to perturbations. The alternative remains unevaluated, and replay results do not establish a general initialization bound.

\paragraph{Reference freshness} New observations update the reconstruction policy and pattern baselines, but distance-based WF still compares reconstructed traffic with the labeled reference collection. If a website changes its delivered content or loading structure, a correctly assembled pattern may move away from its earlier reference embedding. Long-term deployment consequently depends on maintaining current website examples as well as adapting fragment assignment.

\paragraph{Scope of the evidence} Synthetic delays and random removal cover selected perturbations rather than complete network behavior. The automated Chrome/v2Ray collection differs from natural Tor browsing, and cross-validation evaluates the collected traffic distribution.

\paragraph{Defensive implications} The tested defenses retain exploitable website structure. Disrupting local patterns or reducing repeated observations may weaken reconstruction, although effectiveness and browsing latency remain to be evaluated. Defense comparisons depend on the deployed transformations and attack conditions~\cite{mathews2023sok}.

\section{Conclusion}
Unravel combines online traffic disentanglement with offline embedding learning for multi-tab WF. Historical local-pattern rewards and cumulative reward prediction guide burst assembly, and reference embeddings associate reconstructed patterns with monitored websites. Experiments on public traces, perturbed datasets, and automated browsing replay support identification from interleaved and partial traffic under the evaluated conditions. Separating assembly from labeling enables target expansion without changing the model architecture. Cold starts, sparse visits, and rapidly changing traffic remain limitations for continuous WF.

\clearpage
\bibliographystyle{IEEEtran}
\bibliography{reference}
\appendices
\section{Ethics Considerations}
Our evaluation uses public WF datasets and automated website visits from cloud servers under our control. The additional collection records scripted homepage visits rather than participants' personal browsing histories. To limit load on website operators, the browser waits 3--10 seconds after page loading before the next visit and does not submit form data. Packet capture is restricted to the configured proxy port. Delay, capture-loss, and defense experiments transform recorded traces without interfering with other users' live traffic.

Publishing Unravel exposes privacy risks that persist under multi-tab browsing and WF defenses, while also making stronger surveillance techniques available. We present the attack to support assessment and improvement of traffic-analysis defenses. The analyzed packet metadata remains privacy-sensitive despite payload encryption, so restricting collection to our infrastructure does not by itself anonymize raw captures.

\section{Open Science}
\label{app:artifacts}
\paragraph{Artifacts} We provide the source code for Unravel. Experimental settings and data collection procedures are described in Section~\ref{sec:setup} and Appendix~\ref{app:dataset}, respectively.

\paragraph{Data Availability} We publicly release a subset of the traffic traces captured during our automated browsing experiments. The public WF datasets used in the evaluation are cited in Section~\ref{sec:setup}.

\section{Parameters and Sensitivity}
\label{app:parameter}
The parameters used by Unravel are listed in Table~\ref{tab:parameter_set}. Additionally, this paper analyzes the experimental results of Unravel under different hyperparameter settings based on the Deep fingerprinting datasets, focusing on the reward windows size and state size. The window size affects the calculation of the reward value, while the state size impacts the stability of website pattern construction.
\begin{table}[ht]
    \centering
    \caption{Parameter settings}
    \begin{tabular}{ll}
        \toprule
            \textbf{Parameter}                                 & \textbf{Value}         \\ 
        \midrule
            Flow preprocessing window size            & {[}8,16,32{]} \\
            Size of the traffic disentangler CNN                & 3             \\
            Number of Attention Heads for traffic disentangler & 8             \\
            Number of category states                 & 16            \\
            Score table window size                   & 16            \\ 
        \bottomrule
    \end{tabular}
    \label{tab:parameter_set}
\end{table}

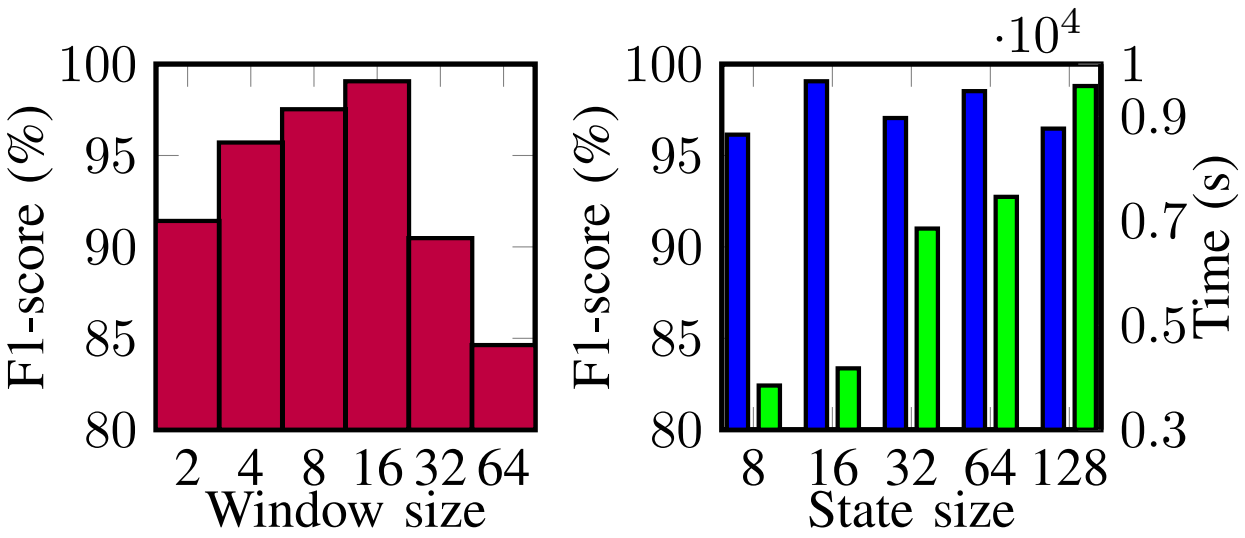
\begin{figure}[htbp]
\centering

\begin{minipage}[b]{0.23\textwidth}
\centering
\subfloat[Window size sensitivity.\label{fig:para_1}]{%
\makebox[\linewidth][c]{\begin{tikzpicture}
\begin{axis}[
    width=\textwidth,
    height=4cm,
    xlabel={Window size},
    ylabel={F1-score (\%)}, yticklabel={\pgfmathparse{100*\tick}\pgfmathprintnumber[fixed,precision=0]{\pgfmathresult}},
    xtick={1,2,3,4,5,6},
    xticklabels={2,4,8,16,32,64},
    ymin=0.8, ymax=1.0,
    ytick={0.8, 0.85, 0.9, 0.95, 1.0},
    grid=none,
    ymajorgrids=false,
    bar width=12pt,
    enlarge x limits=0.1,
    ylabel style={yshift=-6pt},
    xlabel style={yshift=6pt},
    axis line style={line width=1pt},
]

\addplot +[ybar, fill=purple, draw=black, thick,mark=none] coordinates {
    (1, 0.9142)
    (2, 0.9571)
    (3, 0.9753)
    (4, 0.9906)
    (5, 0.9048)
    (6, 0.8463)
};

\end{axis}
\end{tikzpicture}}%
}
\end{minipage}
\begin{minipage}[b]{0.23\textwidth}
\centering
\subfloat[State size sensitivity.\label{fig:para_2}]{%
\makebox[\linewidth][c]{\begin{tikzpicture}
\begin{axis}[
    width=\textwidth,
    height=4cm,
    xlabel={State size},
    ylabel={F1-score (\%)}, yticklabel={\pgfmathparse{100*\tick}\pgfmathprintnumber[fixed,precision=0]{\pgfmathresult}},
    xtick={1,2,3,4,5},
    xticklabels={8,16,32,64,128},
    ymin=0.8, ymax=1.0,
    ytick={0.8, 0.85, 0.9, 0.95, 1.0},
    grid=none,
    ymajorgrids=false,
    bar width=4pt,
    bar shift=-3pt,
    enlarge x limits=0.1,
    legend style={draw=none, fill=none},
    axis line style={line width=1pt},
    ylabel style={yshift=-6pt},
    xlabel style={yshift=6pt},
]

\addplot +[ybar, fill=blue, draw=black, thick,mark=none] coordinates {
    (1, 0.9614)
    (2, 0.9906)
    (3, 0.9705)
    (4, 0.9852)
    (5, 0.9647)
};

\end{axis}

\begin{axis}[
    width=\textwidth,
    height=4cm,
    axis y line*=right,
    axis x line=none,
    ylabel={Time (s)},
    ymin=3000, ymax=10000,
    ytick={3000, 5000, 7000, 9000, 10000},
    ymajorgrids=false,
    grid=none,
    bar width=4pt,
    bar shift=3pt,
    enlarge x limits=0.1,
    ylabel style={yshift=6pt},
    xlabel style={yshift=6pt},
    legend style={draw=none, fill=none},
    axis line style={line width=1pt},
]

\addplot +[ybar, fill=green, draw=black, thick,mark=none] coordinates {
    (1, 3845.87)
    (2, 4174.72)
    (3, 6851.21)
    (4, 7458.54)
    (5, 9580.34)
};

\end{axis}

\end{tikzpicture}}%
}
\end{minipage}

\caption{Reward-window and state-size sensitivity. In (b), blue bars show F1-score on the left axis and green bars show time on the right axis.}
\label{fig:hyperparam_sensitivity_bar}
\end{figure}

Figure~\ref{fig:hyperparam_sensitivity_bar}(a) presents the results of the windows size sensitivity analysis. The analysis evaluates the impact of different window sizes on the F1-score. The results indicate that smaller window sizes, such as 2, result in an F1-score of 91.42\%, which is relatively low due to the inability to capture the local similarities of website fingerprints effectively. As the window size increases to 4 and 8, the F1-score improves significantly to 95.71\% and 97.53\%, respectively. The optimal F1-score of 99.06\% is achieved at a window size of 16, indicating that this setting effectively balances the capture of local similarities without introducing excessive noise. However, further increasing the window size to 32 and 64 results in a decrease in F1-score to 90.48\% and 84.63\%, respectively, which is consistent with larger windows admitting mixed local patterns into reward computation. For state size 8, Figure~\ref{fig:hyperparam_sensitivity_bar}(b) reports an F1-score of 96.14\% and a relatively low time consumption of 3845.87 seconds. As the state size increases, the F1-score peaks at 99.06\% for a state size of 16, with a time consumption of 4174.72 seconds. Among the tested configurations, state size 16 has the highest F1-score while requiring less time than states 32--128. Larger state sizes, such as 32 and 64, result in slightly lower F1-score of 97.05\% and 98.52\%, respectively, with increased time consumption. The largest state size of 128 shows a decrease in F1-score to 96.47\% and the highest time consumption of 9580.34 seconds, suggesting that larger state sizes introduce additional computational overhead without significant performance benefits. The window sweep shows substantial sensitivity, particularly beyond size 16; the state-size sweep shows smaller F1 changes with increasing processing cost. The sweep supports window and state sizes of 16 for the evaluated dataset.
\takeaway{WF accuracy is sensitive to reward-window size, while expanding candidate capacity increases computation without consistently improving website identification.}

\section{Dataset Construction}
\label{app:dataset}
\subsection{Delay-Perturbed Traces}
\label{app:noiseDataset}
To comprehensively evaluate the robustness of deep learning models under realistic network conditions, we have constructed a noise dataset based on the Multitab-WF-Datasets, with a focus on analyzing the impact of network packet delay. Packet delay changes the timing features available to WF models. It arises from multiple contributing factors, including transmission delay, propagation delay, processing delay, and queuing delay, whose contributions vary across network settings. To model this variability, we introduce Poisson-distributed random noise into the timing of individual packets within each traffic trace by applying a stochastic delay, sampled from a Poisson distribution, to each packet in the original dataset. This is a synthetic timing perturbation model. We consider diverse network settings~\cite{wang2012delay,popescu2019latency}~\cite{lee2012maple}, including wide-area networks (WANs), data center networks, and industrial control systems, with a maximum-delay setting of 50 ms. Furthermore, for each sample in the dataset, we set noise ratios of 0.2, 0.4, and 0.6 to construct three distinct datasets, enabling a comparative analysis of baseline models' sensitivity to different levels of noise.

\subsection{Incomplete Captures}
\label{app:incompleteDataset}
In real-world network environments, attackers often struggle to collect complete datasets. To simulate this scenario, we perform packet drop operations on the Multitab-WF-Datasets to construct incomplete traffic datasets. Existing packet loss mechanisms typically involve retransmission and packet overwriting~\cite{argenti1992generalised,anagnostou2003performance}, while data collectors often randomly capture a subset of packets and discard the rest, especially under high-load conditions~\cite{zhao2017high}. To model this behavior, we use the Bernoulli distribution traffic noise~\cite{hespe2023decomposition}. Specifically, for each packet in every sample of the original dataset, we apply drop probabilities of 0.2, 0.4, and 0.6 to generate three distinct datasets. This allows us to evaluate the sensitivity of baseline models to varying levels of packet loss.

\subsection{Defense-Transformed Traces}
\label{app:defenseDataset}
To evaluate the effectiveness of baseline WF attack methods under existing traffic defense mechanisms, we apply three categories of defense techniques—focusing on padding-based, regularization-based, and website anonymization approaches—and construct three corresponding defended datasets based on Multitab-WF-Datasets. WTF-PAD~\cite{juarez2016toward,sirinam2018deep} defends against traffic analysis by obfuscating the flow of network traffic. To apply this defense to the original dataset, we employ a burst-mode strategy. Specifically, we first generate a burst interval histogram based on the inter-arrival times of packets separated by 1 second intervals. We then sample from this histogram to randomly determine the spacing of inserted dummy packets. Meanwhile, the size of each inserted packet is chosen randomly to further enhance website pattern diversity. RegulaTor~\cite{holland2020regulator} obscures genuine traffic characteristics by normalizing packet transmission rates and sizes, thereby standardizing the overall flow pattern. We apply RegulaTor to the original dataset by normalizing both upload and download traffic: we set a fixed transmission rate of 200 bytes per second and introduce an exponential decay factor of 0.5 for subsequent packet transmissions. In cases where no real packet is scheduled for transmission within a given time window, we insert dummy packets of random sizes to maintain the regulated website pattern. Palette~\cite{shen2024real} enhances anonymity by clustering websites with similar website patterns into indistinguishable groups and normalizing their traffic characteristics into a unified shape, thereby preventing attackers from distinguishing among co-grouped sites. For each sample in the original dataset, we design five time slots and define ten anonymity sets. We then perform supermatrix sampling with a probability of 0.8 to determine packet placement across the slots. Empty time slots are filled with dummy packets of random sizes to maintain the uniform traffic profile.

\subsection{Automated Browsing Collection}
\label{app:collectDataset}
To evaluate the effectiveness of WF methods in realistic network environments, we construct a real-world traffic dataset by visiting and capturing traffic from domains listed in the Alexa Top Sites, following the methodology of mainstream prior work~\cite{sirinam2018deep,deng2023robust}~\cite{juarez2016toward}. We develop a Python-based automation system using the Selenium~\cite{selenium_about} framework to browse target websites, and employ Tshark~\cite{tshark_start_here} to capture network packets during the browsing process. To vary collection locations, we collected traffic from 61 cloud server instances distributed across diverse geographic regions, spanning the entirety of 2024 (from January to December). To restrict capture to the configured proxy connection, we deploy a proxy server using v2Ray~\cite{v2ray_project} to route both web access and packet capture modules. Specifically, our data collection procedure consists of the following steps: (\rmnum{1}) Start the proxy server and configure the listening port; (\rmnum{2}) Initiate traffic capture on the designated network interface using Tshark, filtering only traffic sent through the proxy port; (\rmnum{3}) launch a Chrome browser via Selenium and access the target website through the configured proxy; (\rmnum{4}) After the page is fully loaded, wait for a random interval between 3 to 10 seconds before navigating to the next website; (\rmnum{5}) terminate the Tshark packet capture.

We collected both single-label and multi-label traffic datasets from the Alexa Top 1000 domains. The single-label dataset captures traffic generated by visiting only the homepage of each target website, while the multi-label dataset involves more realistic, randomized browsing patterns. Specifically, for each browsing session in the multi-label setting, we randomly select between 2 and 10 websites. For the selected set, we then visit each site in sequence—starting with the current website and randomly choosing from previously visited ones—constructing a user-like access pattern. Our multi-label traffic design introduces higher randomness, where top-ranked websites have a relatively higher probability of being selected. The randomized schedule varies website combinations and visit order. It is an automated workload, not a measurement of natural user behavior, and the Chrome/v2Ray collection is distinct from the public Tor datasets.

\subsection{Transformed Collected Traces}
\label{app:realFlawedDataset}
The realistic-flaw traffic dataset is constructed based on the real-world dataset by randomly applying the noise injection, packet loss, and defense mechanisms introduced above, as well as the untreated original traffic. Each of these processing methods is applied with equal probability. In the case of defense mechanisms, the three types, WTF-PAD, RegulaTor, and Palette, are selected uniformly at random. The mixture evaluates website identification across changing observation conditions.

\section{Identification by Perturbation Type}
\label{app:flawed}
Table~\ref{tab:results3} separates the aggregate robustness experiment by delay ratio, capture-loss ratio, and defense transformation.
\begin{table*}[h]
    \centering
    \caption{Experimental results for Unravel and comparison models with flawed datasets. All metrics are reported in percent.}
    \label{tab:results3}
    \subfloat[Experimental results for Unravel and comparison models with different noise ratio.\label{tab:d_a1}]{
        \begin{tabular}{c|cccc|cccc|cccc}
            \toprule
                \multirow{2}{*}{Model} & \multicolumn{4}{c|}{$R^n{0.2}$}         & \multicolumn{4}{c|}{$R^n{0.4}$}        & \multicolumn{4}{c}{$R^n{0.6}$}         \\ \cmidrule(lr){2-5}  \cmidrule(lr){6-9}  \cmidrule(lr){10-13}
                                    & Precision    & Recall    & F1-score     & AUC    & Precision    & Recall    & F1-score     & AUC    & Precision    & Recall    & F1-score     & AUC    \\
                \midrule
                    AWF                    & 75.89 & 75.97 & 75.93 & 75.93 & 67.61 & 67.56 & 67.58 & 67.62 & 46.64 & 46.75 & 46.69 & 46.73 \\
                    Tik-Tok                & 80.27 & 80.19 & 80.23 & 80.20  & 73.03 & 72.91 & 72.96 & 72.93 & 50.34 & 50.50  & 50.42 & 50.42 \\
                    DF                     & 82.51 & 82.55 & 82.53 & 82.51 & 74.93 & 74.92 & 74.92 & 74.93 & 53.67 & 53.71 & 53.69 & 53.69 \\
                    ARES                   & 84.99 & 84.98 & 84.98 & 84.99 & 82.80  & 82.74 & 82.77 & 82.76 & 57.08 & 57.15 & 57.11 & 57.12 \\
                    Var-CNN                & 86.20  & 86.14 & 86.17 & 86.21 & 83.35 & 83.29 & 83.32 & 83.32 & 60.53 & 60.36 & 60.44 & 60.43 \\
                    RF                     & 86.66 & 86.67 & 86.66 & 86.67 & 86.02 & 86.03 & 86.03 & 86.04 & 63.58 & 63.54 & 63.56 & 63.52 \\
                    Holmes                 & 88.27 & 88.26 & 88.26 & 88.27 & 89.22 & 89.26 & 89.24 & 89.23 & 66.86 & 66.97 & 66.92 & 66.89 \\
                    \textbf{Unravel}          & \textbf{99.07} & \textbf{99.07} & \textbf{99.07} & \textbf{99.07} & \textbf{96.02} & \textbf{96.03} & \textbf{96.03} & \textbf{96.03} & \textbf{85.03} & \textbf{85.05} & \textbf{85.04} & \textbf{85.02} \\
                \bottomrule
        \end{tabular}
    }
    \hfill
    \subfloat[Experimental results for Unravel and comparison models with different incompleteness ratio.\label{tab:d_a2}]{
        \begin{tabular}{c|cccc|cccc|cccc}
            \toprule
            \multirow{2}{*}{Model} & \multicolumn{4}{c|}{$R^I{0.2}$}         & \multicolumn{4}{c|}{$R^I{0.4}$}        & \multicolumn{4}{c}{$R^I{0.6}$}         \\ \cmidrule(lr){2-5}  \cmidrule(lr){6-9}  \cmidrule(lr){10-13}
                                & Precision    &Recall    & F1-score     & AUC    & Precision    & Recall    & F1-score     & AUC    & Precision    & Recall    & F1-score     & AUC    \\
            \midrule
                AWF                    & 44.58       & 44.59       & 44.59       & 44.56 & 39.92       & 39.79       & 39.85       & 39.87 & 36.90        & 36.94       & 36.92       & 36.94 \\
                Tik-Tok                & 48.30        & 48.28       & 48.29       & 48.31 & 44.62       & 44.62       & 44.62       & 44.65 & 41.72       & 41.76       & 41.74       & 41.76 \\
                DF                     & 52.20        & 52.22       & 52.21       & 52.21 & 48.33       & 48.37       & 48.35       & 48.37 & 46.92       & 46.93       & 46.93       & 47.00 \\
                ARES                   & 53.86       & 53.94       & 53.90        & 53.98 & 47.85       & 47.80        & 47.83       & 47.86 & 51.53       & 51.56       & 51.54       & 51.52 \\
                Var-CNN                & 71.81       & 71.80        & 71.81       & 71.81 & 69.41       & 69.43       & 69.42       & 69.40 & 56.64       & 56.56       & 56.59       & 56.57 \\
                RF                     & 74.52       & 74.47       & 74.49       & 74.53 & 71.11       & 71.21       & 71.16       & 71.20 & 61.58       & 61.59       & 61.58       & 61.59 \\
                Holmes                 & 77.74       & 77.75       & 77.74       & 77.75 & 74.07       & 74.06       & 74.06       & 74.09 & 84.27       & 84.29       & 84.28       & 84.28 \\
                \textbf{Unravel}  &\textbf{98.33} & \textbf{98.33} & \textbf{98.33} & \textbf{98.33} & \textbf{97.66} & \textbf{97.58} & \textbf{97.62}& \textbf{97.62} &\textbf{98.77} & \textbf{98.80}& \textbf{98.78}& \textbf{98.79} \\
            \bottomrule
        \end{tabular}
    }
    \hfill
    \subfloat[Experimental results for Unravel and comparison models with different defense method.\label{tab:d_a3}]{
        \begin{tabular}{c|cccc|cccc|cccc}
            \toprule
            \multirow{2}{*}{Model} & \multicolumn{4}{c|}{WTF-PAD Defense}         & \multicolumn{4}{c|}{RegulaTor Defense}        & \multicolumn{4}{c}{Palette Defense}         \\ \cmidrule(lr){2-5}  \cmidrule(lr){6-9}  \cmidrule(lr){10-13}
                                & Precision    & Recall    & F1-score     & AUC    & Precision    & Recall    & F1-score     & AUC    & Precision    & Recall    & F1-score     & AUC    \\
            \midrule
                AWF                    & 49.05     & 48.94     & 48.99     & 49.02 & 42.38     & 42.35     & 42.36     & 42.32 & 39.96     & 40.01     & 39.98     & 40.01 \\
                Tik-Tok                & 51.10      & 51.04     & 51.07     & 51.06  & 46.25     & 46.22     & 46.23     & 46.24 & 44.92     & 44.95     & 44.94     & 44.91 \\
                DF                     & 57.05     & 56.95     & 57.00       & 57.04 & 67.37     & 67.33     & 67.35     & 67.30 & 50.00        & 50.12     & 50.06     & 49.99 \\
                ARES                   & 70.68     & 70.60      & 70.64     & 70.62 & 72.48     & 72.47     & 72.47     & 72.47 & 53.64     & 53.70      & 53.67     & 53.72 \\
                Var-CNN                & 70.94     & 70.96     & 70.95     & 70.95 & 75.55     & 75.56     & 75.55     & 75.56 & 57.64     & 57.66     & 57.65     & 57.59 \\
                RF                     & 76.69     & 76.56     & 76.62     & 76.64 & 78.03     & 78.11     & 78.07     & 78.05 & 61.37     & 61.41     & 61.39     & 61.41 \\
                Holmes                 & 80.52     & 80.54     & 80.53     & 80.53 & 88.80      & 88.78     & 88.79     & 88.78 & 87.04     & 87.10      & 87.07     & 87.07 \\
                \textbf{Unravel}      & \textbf{98.39} & \textbf{98.36} & \textbf{98.38} & \textbf{98.38} & \textbf{98.39}  & \textbf{98.36} & \textbf{98.38} & \textbf{98.38} & \textbf{91.20} & \textbf{91.16} & \textbf{91.18} & \textbf{91.19} \\
            \bottomrule
        \end{tabular}
    }

\end{table*}

We evaluate noise ratios 0.2, 0.4, and 0.6 (Table~\ref{tab:results3}(a)). Unravel's F1-scores are 99.07\%, 96.03\%, and 85.04\%, and its AUC values are 99.07\%, 96.03\%, and 85.02\%. It leads all comparison methods at each ratio, but degrades as perturbations increase. At ratio 0.6, Holmes is the strongest baseline, with F1 66.92\% and AUC 66.89\%; the differences are 18.12 and 18.13 points. RF has F1 63.56\% and AUC 63.52\%.
\takeaway{Unravel retains useful website fingerprints under moderate delays, but stronger timing perturbations can still undermine website identification.}

We remove packets with probabilities 0.2, 0.4, and 0.6 (Table~\ref{tab:results3}(b)). Unravel's F1-scores are 98.33\%, 97.62\%, and 98.78\%. Holmes is the strongest comparison, with 77.74\%, 74.06\%, and 84.28\%. The corresponding F1 differences are 20.59, 23.56, and 14.50 points. The AUC differences are 20.58, 23.53, and 14.51 points. Holmes learns from early traffic~\cite{deng2024robust}, whereas random removal can delete evidence throughout a trace rather than only its tail.
\takeaway{Unravel can identify websites from scattered packet observations, highlighting the value of evaluating incomplete WF traces beyond contiguous traffic prefixes.}

Unravel's F1 is 98.38\% for both WTF-PAD and RegulaTor, and 91.18\% for Palette (Table~\ref{tab:results3}(c)). Relative to Holmes, the differences are 17.85, 9.59, and 4.11 points; the AUC differences are 17.85, 9.60, and 4.12 points. Palette has the lowest Unravel F1 among the tested transformations. This is consistent with traffic-cluster anonymization targeting cross-website similarity~\cite{shen2024real}.
\takeaway{Among the tested WF defenses, Palette challenges Unravel most, suggesting that reducing cross-website fingerprint distinguishability can hinder reconstruction-based attacks.}

\end{document}